\documentclass[aps,pra,twocolumn,amsmath,amssymb,groupedaddress]{revtex4-2}
\usepackage{graphicx}
\usepackage{bm}
\usepackage{hyperref}
\usepackage{xcolor}
 \usepackage[dvipsnames]{xcolor}
\usepackage{booktabs}
\usepackage{siunitx}
\newcommand{\A}{\mathcal{A}}
\newcommand{\At}{\widetilde{\mathcal{A}}}

\newcommand{\Keff}{K_{\mathrm{eff}}}

\begin{document}
	\title{Statistical organization of phase-disordered spectral states in optical fibers}
	\author{Edward Arévalo}
	\affiliation{Instituto de F\'isica, Pontificia Universidad Cat\'olica de Chile, Santiago, Chile}
	\date{December 31, 2026}
	\begin{abstract}
	We investigate the relationship between the deterministic formation of phase-disordered spectral states (PDSS) and ensemble spectral coherence in optical fibers. Ensembles of realizations with slightly different initial conditions are characterized through the Shannon entropy and the effective number of coherent modes. The formation of PDSS is preceded by an approximately 	exponential amplification of the ensemble variability 	of the normalized spectral phase-correlation length 	and coincides with the emergence of a high-dimensional
	modal structure. While broader spectral supports exhibit persistent modal diversity, more restrictive supports reveal a progressive concentration of spectral weight among a few coherent modes, suggesting that weaker spectral components constitute a reservoir of modal diversity. Analysis of the normalized spectral correlation matrix reveals that this heterogeneous statistical organization cannot be attributed solely to the spectral intensity distribution. Frequency-dependent optical attenuation preserves the principal statistical features and can favor the persistence of modal diversity within intermediate spectral supports. These findings demonstrate that statistically complex, high-dimensional ensemble modal structures can emerge through deterministic nonlinear propagation despite strict temporal periodicity.
	\end{abstract}
	\maketitle
	
	\section{Introduction}

Incoherent optical structures constitute an important class of nonlinear wave phenomena. Examples include spectrally incoherent solitons \cite{picozzi_spectral_2008,garnier_unified_2010,kibler_emergence_2011,picozzi_optical_2014,garnier_incoherent_2021,xu_generalized_2014}, which exhibit localized structures in frequency space sustained by noninstantaneous nonlinear interactions, and noise-like pulses in fiber lasers \cite{horowitz_noiselike_1997,kobtsev_generation_2009,turnali_noise-like_2022,kobtsev_noise-like_2023,zhou_investigation_2022,wang_real-time_2022,xu_noise-like_2018}, characterized by complex internal temporal structures and reduced coherence. These systems demonstrate that nonlinear optical propagation can support organized statistical structures even when the underlying optical fields exhibit substantial fluctuations or phase incoherence. Moreover, experimental investigations of noise-like pulses have shown that smooth averaged spectral distributions may conceal significant shot-to-shot fluctuations and loss of coherence \cite{runge_coherence_2013}. These findings illustrate that an apparently organized spectral intensity distribution does not necessarily imply a high degree of statistical coherence.

More generally, the emergence of complex statistical structures through nonlinear optical propagation has been investigated within the framework of statistical nonlinear optics and optical wave turbulence \cite{picozzi_optical_2014}. In parallel, studies of broadband optical fields generated in nonlinear fibers have demonstrated the relevance of two-frequency correlation functions and coherent-mode representations for characterizing their spectral coherence \cite{genty_chapter_2016}. These developments provide a broader framework for investigating the relationship between nonlinear spectral evolution and the statistical organization of optical fields.

An important question in this context is how the development of spectral phase disorder during nonlinear propagation affects the statistical coherence of an ensemble of initially similar optical fields. In particular, does the deterministic formation of a phase-disordered spectral state necessarily imply a loss of ensemble coherence? Phase-disordered spectral states (PDSS) provide an opportunity to investigate this question because they emerge from initially ordered optical fields through deterministic nonlinear propagation, without externally imposed stochastic perturbations \cite{arevalo_deterministic_2026}. The distinction between spectral phase disorder and ensemble spectral coherence is particularly relevant to these states, since the former characterizes the internal phase organization of an individual optical field, whereas the latter describes statistical correlations of the spectral field across an ensemble of realizations. Consequently, the emergence of spectral phase disorder does not necessarily imply ensemble decoherence, and the relationship between these phenomena must be established from the underlying nonlinear dynamics. Beyond establishing this relationship, the deterministic and temporally periodic nature of PDSS raises a broader question concerning the extent to which nonlinear propagation can transform initially small differences between optical fields into a statistically complex ensemble modal structure.

In classical optical coherence theory, first-order coherence is characterized by statistical correlations of the optical field, commonly expressed through ensemble-averaged field correlation functions \cite{mandel_optical_1995,wolf_introduction_2007}. In the spectral domain, these correlations can be represented by an ensemble-averaged spectral correlation matrix, whose coherent-mode decomposition describes the distribution of spectral power among orthogonal modes. The Shannon entropy of the normalized eigenvalue distribution provides a quantitative measure of the modal complexity of the ensemble, with increasing entropy indicating a broader distribution of spectral weight among coherent modes rather than a universal reduction of optical coherence \cite{wolf_new_1982,starikov_coherent-mode_1982,yamazoe_numerical_2011,genty_chapter_2016}. 

Given the substantial redistribution of spectral power accompanying PDSS formation, a further question concerns how spectral components of different intensities contribute to the emergence and persistence of a high-dimensional ensemble modal structure. Addressing this question requires examining the respective roles of spectral intensity weighting and the underlying spectral correlations. In the present work, we construct ensembles of deterministic realizations with slightly different initial conditions to investigate these aspects of nonlinear spectral evolution.

The physical system considered here consists of a temporally periodic optical field  propagating in a single-mode fiber under the combined action of  dispersion, Kerr nonlinearity, and delayed Raman scattering \cite{agrawal_nonlinear_2019,picozzi_spectral_2008}. The choice of periodic initial conditions is motivated by their ability to generate PDSS with minimal accompanying spectral radiation, whereas nonperiodic profiles can produce substantial radiation that complicates the identification and characterization of the resulting states \cite{arevalo_deterministic_2026}. Among the periodic profiles investigated, flat-top pulses have been found to favor PDSS formation over shorter propagation distances than smoother profiles, such as harmonic modulations, and are therefore adopted in the present study. The statistical evolution of the resulting spectral states is characterized through the Shannon entropy and the effective number of coherent modes, while the spectral phase-correlation length provides a complementary description of phase organization within individual realizations. Particular attention is devoted to the contribution of spectral components of different intensities to the ensemble modal structure. To distinguish the influence of spectral intensity weighting from that of the underlying spectral correlations, we consider both the spectral correlation matrix and its normalized counterpart. We further investigate how frequency-dependent optical attenuation influences the evolution and robustness of the resulting ensemble modal structure. This approach allows us to investigate how deterministic nonlinear propagation transforms initially similar optical fields into statistically complex ensembles and how the resulting modal structure evolves under the combined influence of spectral power redistribution, dispersion, and optical attenuation.

\section{Physical model \label{model1}}

In a reference frame moving at the group velocity corresponding to the reference frequency $\omega_{\mathrm{ref}}$, the complex field envelope $\A(z,t)$, normalized such that $|\A(z,t)|^2$ represents the instantaneous optical power in watts, evolves according to the generalized nonlinear Schrödinger equation
\begin{equation}
	\begin{aligned}
		\frac{\partial \A}{\partial z}
		={}&i\widehat{D}(i\partial_t)\A\\
		&+i\gamma(1-f_R)(1+i\tau_s\partial_t)
		\left[|\A|^2\A\right]\\
		&+i\gamma f_R(1+i\tau_s\partial_t)
		\left[
		\A\int_0^\infty R(t')|\A(z,t-t')|^2dt'
		\right]\\
		&-\frac{1}{2}\widehat{\alpha}\A,
	\end{aligned}
	\label{eq1}
\end{equation}
where the linear dispersion operator is defined as
\begin{equation}
	\widehat{D}(i\partial_t)
	=\sum_{n=2}^{3}\frac{\beta_n}{n!}(i\partial_t)^n,
	\label{eq2}
\end{equation}
with $\beta_2$ and $\beta_3$ denoting the second- and third-order dispersion coefficients, respectively.

Unlike in Ref.~\cite{arevalo_deterministic_2026}, where the dispersion coefficients were recalculated during propagation according to the evolving spectral centroid, here we adopt a fixed reference frequency
$\omega_{\mathrm{ref}}=2\pi c/\lambda_{\mathrm{ref}}$, where $\lambda_{\mathrm{ref}}$ is the reference wavelength and $c$ is the speed of light in vacuum. The dispersion coefficients are evaluated at $\omega_{\mathrm{ref}}$ and kept constant throughout propagation, ensuring that all
realizations evolve under the same linear dispersion operator
and share a common spectral reference for the subsequent
ensemble correlation analysis. In the frequency domain,
the dispersion operator is given by
\begin{equation}
	D(\Omega)=\frac{\beta_2}{2}\Omega^2+
	\frac{\beta_3}{6}\Omega^3,
	\label{disp1}
\end{equation}
where $\Omega=\omega-\omega_{\mathrm{ref}}$.

\begin{figure}[t]
	\centering
	\includegraphics[width=0.43\textwidth]{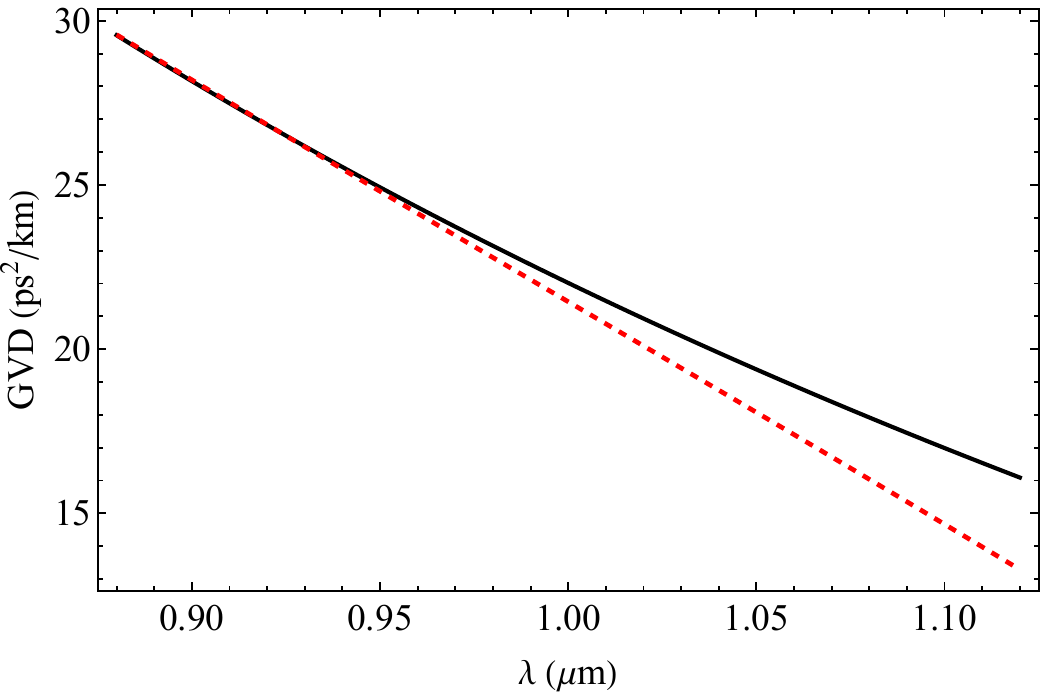}
	\caption{(Color online) Comparison between the
		group-velocity dispersion (GVD) obtained directly
		from the Sellmeier relation (red dashed line) and the
		effective GVD resulting from the third-order dispersion
		model with fixed coefficients (black solid line) over
		the wavelength range spanned by the evolving spectral
		centroid.}
	\label{f00}
\end{figure}

As in Ref.~\cite{arevalo_deterministic_2026}, we choose
$\lambda_{\mathrm{ref}}=0.9\,\mu\mathrm{m}$, with dispersion
coefficients $\beta_2=28.16\,\mathrm{ps}^2/\mathrm{km}$
and $\beta_3=2.94\times10^{-2}\,\mathrm{ps}^3/\mathrm{km}$,
evaluated at $\omega_{\mathrm{ref}}$ using the Sellmeier
relation for silica \cite{agrawal_nonlinear_2019}.
Although these coefficients remain constant throughout
propagation, the dispersion operator defined by
Eq.~(\ref{disp1}) gives rise to a wavelength-dependent
effective group-velocity dispersion (GVD), given by
\begin{equation}
	\beta_2^{\mathrm{eff}}(\lambda)
	\equiv \frac{d^2D}{d\Omega^2}
	=\beta_2+2\pi c\beta_3
	\left(\frac{1}{\lambda}
	-\frac{1}{\lambda_{\mathrm{ref}}}\right).
\end{equation}
To assess the implications of keeping the dispersion
coefficients fixed, Fig.~\ref{f00} compares the resulting
effective GVD (black solid line) with that obtained directly
from the Sellmeier relation (red dashed line)
\cite{agrawal_nonlinear_2019}. As expected, the two profiles
are in close agreement in the vicinity of the reference
wavelength, where PDSS formation initially takes place.
Although they gradually depart from each other at longer
wavelengths, both describe a progressive reduction in the
GVD while remaining within the normal dispersion regime
over the wavelength range spanned by the evolving spectral
centroid. The adopted model thus preserves the essential
dispersive features associated with the Raman-induced
spectral evolution.

In Eq.~(\ref{eq1}), $\gamma=1\,\mathrm{W}^{-1}\mathrm{km}^{-1}$
is the nonlinear coefficient,
$\tau_s=1/\omega_{\mathrm{ref}}=0.478\,\mathrm{fs}$
accounts for self-steepening \cite{boyd_nonlinear_2008},
and the operator $\widehat{\alpha}$ describes
frequency-dependent linear attenuation. The choice of
reference wavelength also allows us to investigate PDSS
formation in a spectral region where optical attenuation
is relevant to the nonlinear propagation dynamics.
Unless otherwise specified, the analysis is performed
under lossless propagation conditions ($\widehat{\alpha}=0$).
The wavelength-dependent attenuation profiles adopted in
the simulations are shown in Appendix~\ref{app1}.

The delayed Raman contribution is characterized by the
fractional coefficient $f_R=0.245$ and the causal response
function \cite{agrawal_nonlinear_2019}
\begin{equation}
	R(t)=f_a h_a(t)+f_b h_b(t),
	\label{response1}
\end{equation}
where
\begin{align}
	h_a(t)&=
	\frac{\tau_1^2+\tau_2^2}{\tau_1\tau_2^2}
	e^{-t/\tau_2}
	\sin\left(\frac{t}{\tau_1}\right),
	\label{response2}\\
	h_b(t)&=
	\frac{2\tau_b-t}{\tau_b^2}
	e^{-t/\tau_b}.
	\label{response3}
\end{align}
The parameters are $f_a=0.79$, $f_b=0.21$,
$\tau_1=12.2\,\mathrm{fs}$,
$\tau_2=32\,\mathrm{fs}$, and
$\tau_b=96\,\mathrm{fs}$
\cite{agrawal_nonlinear_2019}.

The simulations use a split-step Fourier method
\cite{agrawal_nonlinear_2019} with periodic temporal
boundary conditions. The temporal window of duration
$T=50\,\mathrm{ps}$ is discretized using $N_t=2^{13}$
equally spaced grid points, yielding a temporal resolution
of $\Delta t=T/N_t\simeq6.1\,\mathrm{fs}$ and a spectral
resolution of $\Delta f=1/T=20\,\mathrm{GHz}$.
The corresponding numerical spectral window spans
$163.84\,\mathrm{THz}$ and is centered at the reference
frequency. The longitudinal integration step is
$\Delta z=10^{-5}\,\mathrm{km}$, and the maximum
propagation distance is $z_{\max}=10\,\mathrm{km}$.

The numerical robustness of the results was assessed
by reducing the longitudinal integration step and
increasing the temporal resolution. Both tests
reproduced the characteristic propagation distances
associated with PDSS formation, as well as the
principal features of the ensemble statistical
behavior discussed in the subsequent sections.

Unlike in Ref.~\cite{arevalo_deterministic_2026}, where the
spectral window was shifted to follow the evolving spectral
centroid, here it remains fixed throughout propagation,
preserving the relative spectral displacements that develop
between initially similar fields as part of the ensemble
dynamics. The temporal discretization is chosen to provide
a spectral window sufficiently broad to accommodate the
Raman-induced spectral evolution over the entire propagation
interval while remaining within a physically meaningful
frequency range. For a fixed temporal window, increasing
the number of grid points extends the numerical spectral
window and may eventually introduce negative absolute
optical frequencies, which lie outside the intended range
of the envelope description.

\begin{figure*}[t]
	\centering
	\centerline{
		\includegraphics[width=0.43\textwidth]{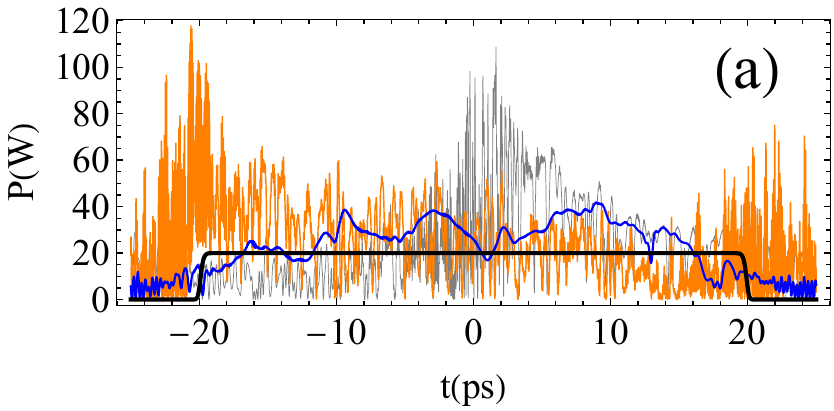}
		\hspace{5mm}
		\includegraphics[width=0.4\textwidth]{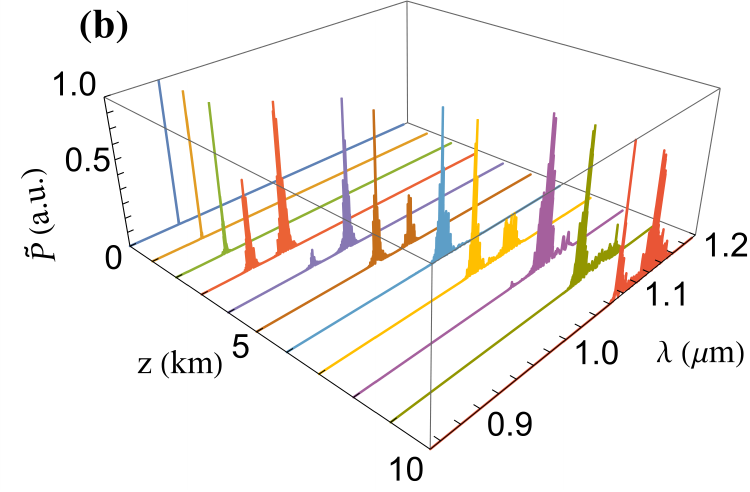}}
	\vspace{2mm}
	\centerline{
		\includegraphics[width=0.42\textwidth]{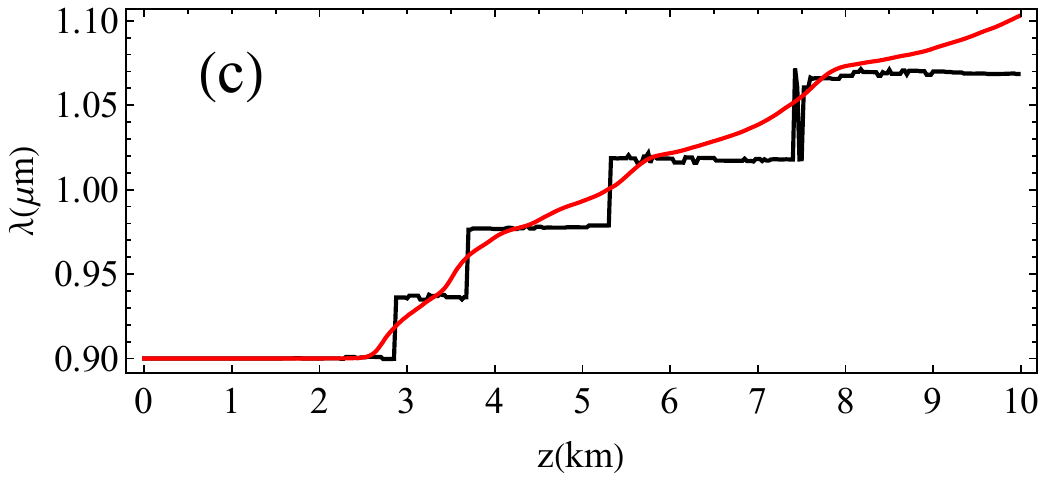}
		\includegraphics[width=0.42\textwidth]{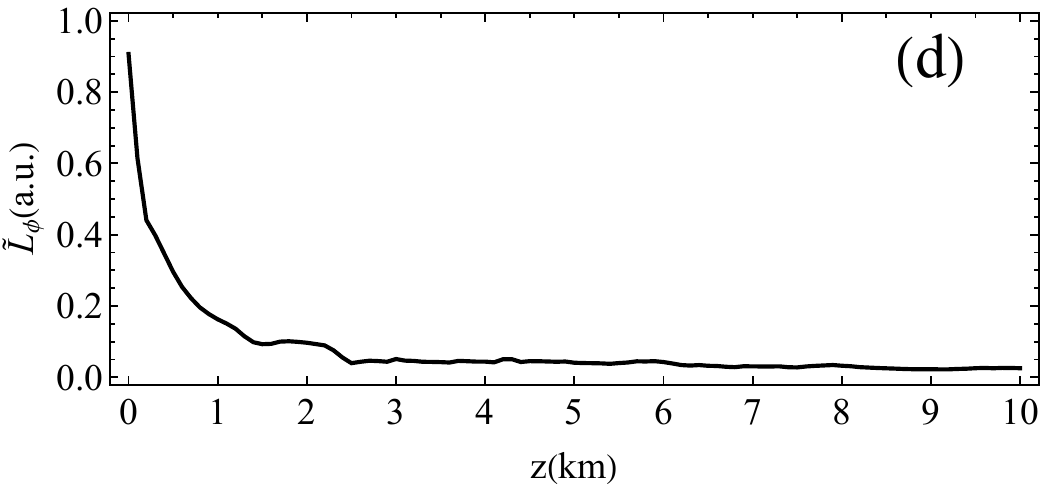}}
	
	\caption{(Color online)
		Temporal and spectral evolution of an initially flat-top
		pulse with $P_{\mathrm{ft}}=20\,\mathrm{W}$, $T=50$ ps, $\tau_D=0.23$, $\tau_{\mathrm{ft}}=40\,\mathrm{ps}$,  and an energy per period of approximately
		$800$ pJ.
		(a) Temporal power profiles at different propagation
		distances: $z=0$ km (black line), $z=2$ km (blue line),
		$z=4$ km (orange line), and $z=6$ km (gray line).
		(b) Evolution of the optical power spectrum in wavelength
		space. The initial spectrum is centered at
		$\lambda_0(0)=0.9\,\mu$m. Each spectrum is independently
		normalized to its maximum value, and colors are used
		solely to distinguish the curves.
		(c) Evolution of the spectral centroid, $\lambda_0(z)$
		(red line), and the wavelength corresponding to the
		maximum spectral power, $\lambda_{\max}(z)$ (black line).
		(d) Evolution of the normalized spectral phase-correlation
		length, $\tilde{L}_{\phi}$, showing an initial decrease
		followed by a nearly stationary regime.}
	\label{f01}
\end{figure*}

The initial condition consists of a periodic train of
flat-top pulses with smooth temporal edges.
Within each temporal period ($-T/2\leq t<T/2$), the field
is described by a kink--antikink profile,
\begin{equation}
	\begin{aligned}
		\A(0,t)=\frac{\sqrt{P_\mathrm{ft}}}{2}\bigg[
		&\tanh\!\left(\frac{t-\tau_{\mathrm{ft}}/2}{\tau_D}\right)\\
		-&\tanh\!\left(\frac{t+\tau_{\mathrm{ft}}/2}{\tau_D}\right)
		\bigg],
	\end{aligned}
	\label{initialfiel1}
\end{equation}
with $\A(0,t+T)=\A(0,t)$, where $\tau_{\mathrm{ft}}$ is the nominal plateau duration
and $\tau_D$ ps characterizes the temporal width of the pulse edges. The temporal period and pulse parameters are chosen
such that the initial field amplitude is negligible at
the boundaries of the temporal window, thereby minimizing
numerical artifacts associated with the periodic extension
of the field. Under the condition $T>\tau_{\mathrm{ft}}\gg\tau_D$
considered here, $P_{\mathrm{ft}}$ represents, to a very
good approximation, the initial peak power of the
flat-top pulse,
\begin{equation}
	P_{\mathrm{ft}}\simeq|\A(0,0)|^2.
	\label{PowerRelation1}
\end{equation}
See Fig. \ref{f01} for the corresponding values.

\section{Single-realization dynamics revisited \label{single1}}

Before examining the statistical properties of the ensemble,
we revisit the nonlinear evolution of an individual
realization under the conditions adopted in the present work.
Although the formation of phase-disordered spectral states
was established in Ref. \cite{arevalo_deterministic_2026},
their characterization under these conditions provides the
physical background for interpreting the subsequent evolution
of ensemble coherence and modal complexity.

Figure \ref{f01}(a) illustrates the temporal evolution of
the initially flat-top pulse. We consider a maximum propagation distance of
$z_{\max}=10$ km. As propagation proceeds,
the nearly uniform power distribution develops increasingly
irregular temporal modulations. While relatively smooth
variations are observed at $z=2$ km, pronounced intensity
fluctuations and narrow temporal peaks emerge at $z=4$ km
and $z=6$ km, revealing a substantial restructuring of the
initially ordered waveform. Despite this increasingly complex temporal structure,
the field retains its imposed temporal periodicity.

The corresponding spectral evolution is shown in Fig.~\ref{f01}(b). Starting from a spectrum centered at $\lambda_0(0)=0.9\,\mu$m, the optical field undergoes a progressive redshift accompanied by the appearance of distinct spectral components associated with successive Raman transitions. This behavior is further illustrated in Fig.~\ref{f01}(c), which compares the spectral centroid, $\lambda_0(z)$, with the wavelength of maximum spectral power, $\lambda_{\max}(z)$. Here,
\begin{equation}
	\lambda_{0}(z)=\frac{2\pi c}{\omega_{0}(z)}
\end{equation}
where $\omega_{0}(z)$ is the spectral centroid in the frequency domain
\begin{equation}
	\omega_0(z) = \frac{\int \omega \, |\tilde{\mathcal{A}}(z,\omega)|^2 \, d\omega}{\int |\tilde{\mathcal{A}}(z,\omega)|^2 \, d\omega}.
	\label{centroidEq}
\end{equation}
Notice that $|\tilde{\mathcal{A}}(z,\omega)|^2$ is the spectral power density of the optical field.
While $\lambda_{0}(z)$, in Fig.~\ref{f01}(c),  exhibits a continuous redshift, $\lambda_{\max}(z)$ follows a staircase-like evolution, with abrupt transitions between relatively stationary regions. These observations reveal the coexistence of continuous spectral redistribution and discrete changes in the dominant spectral component.

The development of spectral phase disorder is characterized by the normalized spectral phase-correlation length, $\tilde{L}_{\phi}$ \cite{arevalo_deterministic_2026}, which measures the extent of spectral phase correlations relative to the spectral bandwidth. Smaller values indicate that phase correlations persist over a progressively narrower fraction of the spectrum. This measure is defined explicitly in Sec.~\ref{ensemble1}. As shown in Fig. \ref{f01}(d), $\tilde L_\phi$ decreases
rapidly during the initial stages of propagation, reaching
a characteristic depression at approximately $z=2.5$ km,
associated with the formation of a PDSS
\cite{arevalo_deterministic_2026}. Beyond this distance,
$\tilde L_\phi$ approaches a nearly stationary regime,
with small fluctuations around 0.04--0.05, despite the
continuing spectral redshift and successive Raman
transitions shown in Figs. \ref{f01}(b) and \ref{f01}(c).
Thus, the establishment of a nearly stationary degree of
spectral phase disorder does not preclude substantial
redistribution of spectral power during propagation. The characteristic propagation distance associated with PDSS formation provides a natural reference for examining
the statistical evolution of ensembles of initially similar
optical fields. Of particular interest is whether the
development of spectral phase disorder is accompanied by
an amplification of the differences among realizations
and a corresponding change in their ensemble modal
structure.

\section{Ensemble variability of the normalized spectral phase-correlation length \label{ensemble1}}

To investigate how initially small differences between
optical fields evolve during PDSS formation, we consider
two ensembles, each consisting of 100 deterministic
realizations. The ensembles are constructed by introducing
small variations in either the initial carrier frequency
or the peak power, while retaining the physical model
and numerical conditions established in Sec.~\ref{model1}.

Both ensembles are constructed from a common reference
field $\A_{\mathrm{ref}}(0,t)$, given by the flat-top
profile defined in Eq.~(\ref{initialfiel1}), with a
reference wavelength $\lambda_{\mathrm{ref}}=0.9\,\mu\mathrm{m}$
and a reference peak power $P_{\mathrm{ref}}=20\,\mathrm{W}$,
defined according to Eq.~(\ref{PowerRelation1}).

For the carrier-frequency ensemble, the initial carrier
frequency of the $m$th realization is specified by
$\omega_0^{(m)}(0)=\omega_{\mathrm{ref}}+2\pi b_m$,
where $b_m$ ranges from $-0.005$ to $0.0049$ THz in
increments of $0.0001$ THz. The maximum relative
frequency deviation from the reference value is
approximately $1.5\times10^{-5}$. The frequency offset
is introduced through a linear temporal phase modulation
of the reference field,
\begin{equation}
	\A_m(0,t)=\A_{\mathrm{ref}}(0,t)
	\exp(-i2\pi b_m t).
\end{equation}
These perturbations modify
only the initial field, leaving the reference frequency
and the dispersion operator unchanged. Physically, these small variations in the initial carrier
frequency can also be interpreted as variations in the
initial group velocity of the pulse trains, while
preserving their initial temporal intensity profile
and repetition period.

For the peak-power ensemble, the initial peak power of
the $m$th realization is defined as
$P^{(m)}=P_{\mathrm{ref}}(1+\delta_m)$, where $\delta_m$
ranges from $-5\times10^{-5}$ to $4.9\times10^{-5}$
in increments of $10^{-6}$. These power variations
correspond to a maximum relative field-amplitude
deviation of approximately $2.5\times10^{-5}$.
The perturbation is introduced by rescaling the
amplitude of the reference field while preserving
its temporal profile,
\begin{equation}
	\A_m(0,t)=\sqrt{1+\delta_m}\,
	\A_{\mathrm{ref}}(0,t).
\end{equation}

Both ensembles thus involve controlled perturbations
of comparable relative magnitudes, of order $10^{-5}$,
associated with two physically distinct properties of
the initial field. All realizations evolve according
to the same governing equation on a common numerical
spectral grid, without the introduction of stochastic
perturbations. This construction allows us to assess
the extent to which the emergence and subsequent
evolution of the ensemble modal structure depend on
the nature of the initial perturbation.

\begin{figure}[t]
	\centering
	\centerline{\includegraphics[width=0.43\textwidth]{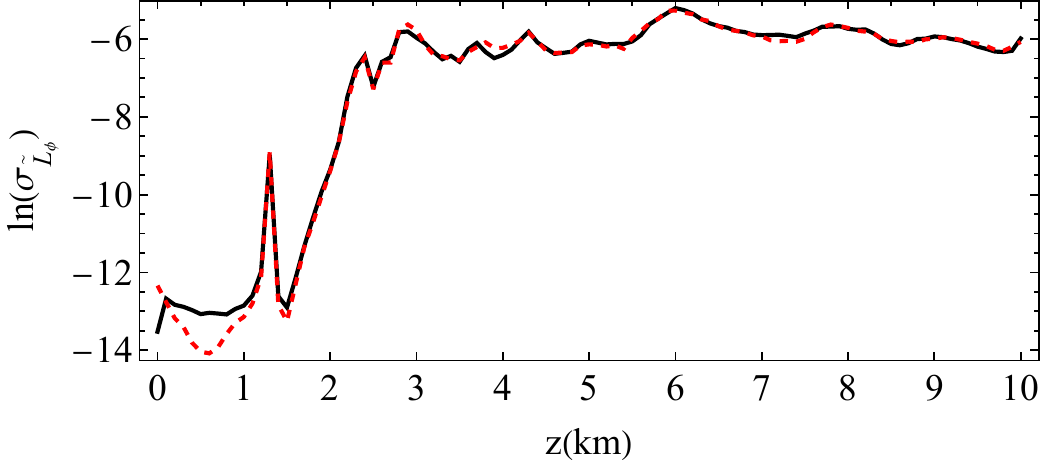}}
		
	\caption{(Color online) Evolution of $\ln[\sigma(\widetilde L_\phi)]$ with propagation distance for ensembles with variations in the initial carrier frequency (solid black) and peak power (dashed red). Each ensemble consists of 100 deterministic realizations.}
	\label{f02}
\end{figure}

As a preliminary step toward characterizing the statistical evolution of the ensemble, we examine whether the characteristic depression and subsequent stationary behavior of the normalized spectral phase-correlation length, previously associated with the formation of phase-disordered spectral states, are accompanied by changes in the variability among realizations. For each realization, let \(\widetilde A_m(z,\omega)\) denote the complex spectral amplitude. The normalized spectral phase-correlation function is defined as
\begin{equation}
C_m(z,\delta\omega)=
\frac{\int  \At_m(z,\omega+\delta\omega)
	\At_m^*(z,\omega)\,d\omega}
{\int|\At_m(z,\omega+\delta\omega)|
	|\At_m(z,\omega)|\,d\omega}.
\end{equation}
The corresponding phase-correlation length and its bandwidth-normalized counterpart are given by
\begin{equation}
L_{\phi,m}(z)=\int_0^\infty |C_m(z,\delta\omega)|\,d(\delta\omega),
\quad
\widetilde L_{\phi,m}(z)=\frac{L_{\phi,m}(z)}{B_m(z)},
\end{equation}
where
\begin{equation}
B_m(z)=
\sqrt{
	\frac{
		\displaystyle\int
		[\omega-\omega_0^{(m)}(z)]^2
		|\widetilde A_m(z,\omega)|^2\,d\omega
	}{
		\displaystyle\int
		|\widetilde A_m(z,\omega)|^2\,d\omega
	}
}.
\end{equation}
is the rms spectral bandwidth of the \(m\)th realization.

The ensemble-averaged normalized phase-correlation length, 
\begin{equation} 
	\left\langle\tilde L_{\phi,m}(z)\right\rangle	
	=
	\frac{1}{M}\sum_{m=1}^{M}
	\tilde L_{\phi,m}(z),
\end{equation}
 where $M$ is the number of realizations,  closely reproduces the behavior observed for a single realization, in Fig. \ref{f01}(d), including the characteristic depression near $z=2.5$ km and the subsequent nearly stationary regime. However, the standard deviation, 
  \begin{equation}
 \sigma_{\tilde L_\phi}(z)=
 \sqrt{
 	\frac{1}{M}
 	\sum_{m=1}^{M}
 	\left[
 	\tilde L_{\phi,m}(z)
 	-
 	\left\langle\tilde L_{\phi,m}(z)\right\rangle
 	\right]^2
 },
 \end{equation}
reveals a more pronounced evolution of the differences among realizations. As shown in Fig.~\ref{f02}, the variability remains extremely small during the initial stages of propagation, followed by a rapid, approximately linear increase in $\ln[\sigma_{\widetilde L_\phi}(z)]$ between $z=1.5$ and $2.5$ km, indicating an approximately exponential amplification of the standard deviation over this interval. Notice that the development of spectral phase disorder through
modulation instability was established in Ref. \cite{arevalo_deterministic_2026}. Interestingly, the characteristic depression of the ensemble-averaged phase-correlation length near $z=2.5$ km occurs when the standard deviation has already approached a substantially higher level, beyond which it exhibits fluctuations without sustained growth. This suggests that the development of PDSS is preceded by a propagation regime characterized by enhanced sensitivity to initial conditions. Remarkably, the ensembles constructed from small variations in the initial carrier frequency and peak power display nearly identical behavior, suggesting that the observed amplification of variability is primarily associated with the underlying nonlinear dynamics rather than the specific type of initial perturbation. These results indicate that the development of spectral phase disorder is accompanied by an enhanced sensitivity of the normalized phase-correlation length to small differences in the initial conditions.

To assess the sensitivity of these results, shown in Fig.~\ref{f02}, to the ensemble
size, we also calculated the standard deviation using a
subset of 50 realizations. The resulting evolution closely
reproduces that obtained with 100 realizations, both during
the approximately exponential amplification of variability
and in the subsequent regime of fluctuations. This close
agreement indicates that an ensemble of 100 realizations
is sufficient to characterize the statistical behavior
of the normalized spectral phase-correlation length
under the conditions considered here. The influence of
the ensemble size on the statistical characterization
of the modal structure is further examined in Sec. \ref{etnrropyevolution1}.

Although these results reveal an enhanced sensitivity
of the normalized spectral phase-correlation length to
small differences in the initial conditions, they do not
establish how the correlations between complex spectral
amplitudes evolve across the ensemble. To address this
question, we introduce the spectral correlation matrix
and examine its coherent-mode structure through the
Shannon entropy and the effective number of modes.

\section{Ensemble Coherence and Modal Complexity}

The statistical characterization of the ensemble is based
on the spectral correlation matrix, whose coherent-mode
decomposition provides the basis for calculating the
Shannon entropy and the effective number of coherent modes.
Particular attention is given to the selection of spectral
components entering the construction of this matrix.
As a complementary diagnostic, we introduce the normalized
spectral correlation matrix, which allows us to examine
the correlations between complex spectral amplitudes
relative to their respective spectral power levels.

\subsection{Spectral Correlation Matrix}

\begin{figure*}[t]
	\centerline{\includegraphics[width=0.9\textwidth]{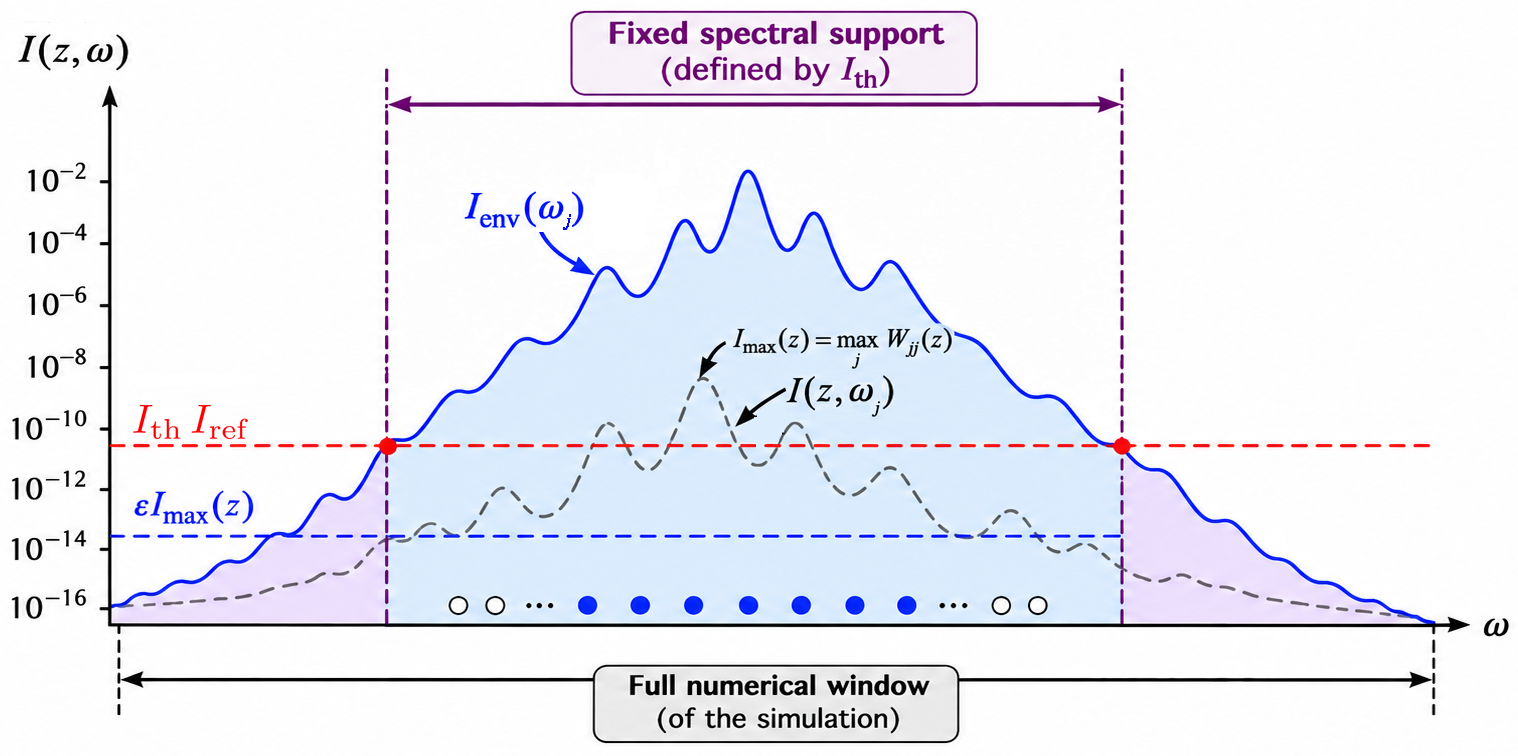}}
	\caption{Schematic illustration of the fixed spectral support and the spectral occupation fraction. The maximum spectral envelope $I_{\rm env}(\omega)$ [solid blue line defined by Eq. (\ref{eq:envelope})],  obtained over the entire analyzed propagation interval, determines the fixed spectral support [light-blue shaded region defined by Eq(\ref{eq:fixed})] through the threshold $I_{\rm th}I_{\rm ref}$ (horizontal dashed red line). The light-purple shaded regions represent frequency components excluded from the fixed spectral support but contained within the full numerical window. The ensemble-averaged spectrum $I(z,\omega_j)$ [defined in Eq. (\ref{eq:meanintensity1})] at a given propagation distance $z$ is represented by the dashed gray line. Filled [$W_{jj}\ge\epsilon  I_{\max}(z)$] and open [$W_{jj}<\epsilon  I_{\max}(z)$] circles denote retained frequency components, $\omega_j$,   whose mean spectral intensities are greater than or equal to, and below, the occupation threshold $\epsilon I_{\max}(z)$ (horizontal dashed blue line), respectively, where $I_{\max}(z)=\max_j W_{jj}(z)$. The spectral occupation fraction associated with the
		threshold $\epsilon$ is introduced in Sec.\ref{sec6}.
	}\label{fig:fix}
\end{figure*}

To characterize the spectral correlations within the
ensemble, we consider a common set of discrete frequencies,
$\mathcal F=\{\omega_j\}_{j=1}^{N_\omega}$, selected from
the numerical spectral window according to the criteria
introduced in Sec. \ref{levels1}. This set is identical for all
realizations, ensuring that ensemble averages are evaluated
at the same physical frequencies. The spectral correlation
matrix is defined as

\begin{equation}
	W_{ij}(z)=\frac{1}{M}\sum_{m=1}^{M}
	\widetilde A_m(z,\omega_i)\widetilde A_m^*(z,\omega_j),
	\quad i,j=1,\ldots,N_\omega,
\end{equation}
where $M$ is the number of realizations and $N_\omega$ is the number of retained frequency components. The diagonal elements of this Hermitian positive-semidefinite matrix,
\begin{equation}
	W_{ii}(z)=\frac{1}{M}\sum_{m=1}^{M}
	|\widetilde A_m(z,\omega_i)|^2,
	\label{eq:meanintensity}
\end{equation}
represent the ensemble-averaged spectral power 
\begin{equation}
I(z,\omega_i)\equiv W_{ii}(z).
\label{eq:meanintensity1}
\end{equation}
Consequently, the trace of the matrix,
\begin{equation}
	\mathrm{Tr}\,W(z)=\sum_{i=1}^{N_\omega}I(z,\omega_i),
\end{equation}
is proportional to the ensemble-averaged spectral power integrated over the selected frequencies, with a proportionality factor determined by the frequency discretization and the Fourier-transform convention.

Since $W(z)$ is Hermitian and positive semidefinite,
it admits a coherent-mode decomposition of the form
\begin{equation}
	W_{ij}(z)=\sum_{k=1}^{r}
	\lambda_k^{(W)}(z)u_{k,i}(z)u_{k,j}^{*}(z),
\end{equation}
where $\lambda_k^{(W)}(z)$ are the nonzero eigenvalues,
$u_{k,i}(z)$ are the components of the corresponding
orthonormal eigenvectors, and $r=\operatorname{rank}(W)$.
The relative contribution of each coherent mode to the
total spectral power within the selected support is
quantified by the normalized eigenvalue weights,
\begin{equation}
p_k^{(W)}(z)=
\frac{\lambda_k^{(W)}(z)}{\operatorname{Tr}W(z)},
\qquad \sum_k p_k^{(W)}(z)=1.
\end{equation}
The coherent-mode distribution is characterized by two complementary diagnostics: the Shannon entropy, $S_W$, and the effective number of modes, defined as
\begin{equation}
	S_W(z)=-\sum_{k:p_k^{(W)}>0}p_k^{(W)}\ln p_k^{(W)}\label{eq:entropy}
\end{equation}
and
\begin{equation}
	\Keff^{(W)}(z)=\left[\sum_k\left(p_k^{(W)}\right)^2\right]^{-1}. \label{eq:keff}
\end{equation}
The Shannon entropy characterizes the distribution of
spectral weight among the coherent modes, whereas
$K_{\mathrm{eff}}^{(W)}$ provides a measure of the
effective modal dimension, giving greater weight to
the dominant modal contributions. Both quantities
characterize the ensemble modal structure, but differ
in their sensitivity to weakly populated modes.

Since the spectral correlation matrix is constructed
from $M$ realizations and $N_\omega$ selected frequencies,
its rank satisfies
$\operatorname{rank}(W)\leq\min(M,N_\omega)$.
Under the conditions considered here, $N_\omega\geq M$,
so that the maximum possible entropy is $\ln M$.
Accordingly, we introduce the normalized Shannon entropy,
\begin{equation}
	\tilde S_W(z)=\frac{S_W(z)}{\ln M}.
	\label{eqshannon}
\end{equation}
The effective number of modes, $K_{\mathrm{eff}}^{(W)}$,
is retained in its unnormalized form to preserve its
direct interpretation as an effective modal dimension.

\subsection{Fixed spectral support and threshold controls\label{levels1}}

During nonlinear propagation, the redistribution of
spectral power modifies the relative contributions of
different frequency components to the ensemble modal
structure. To examine how this structure depends on the spectral
region considered, we introduce a relative intensity
threshold $I_{\rm th}$ based on the ensemble-averaged
spectral power distribution defined in Eq. (\ref{eq:meanintensity1}),
evaluated over the full numerical frequency grid.
 The propagation-dependent spectral support
is then defined as
\begin{equation}
	\mathcal F_{\rm var}(z;I_{\rm th})=
	\left\{i: I(z,\omega_i)>I_{\rm th}I_{\rm ref}\right\},
	\label{eq:mask}
\end{equation}
where $I_{\rm ref}$ is the maximum spectral power attained by any realization over the entire propagation interval, $0\leq z\leq10$ km, and across all sampled frequencies. Explicitly,
\begin{equation}
	I_{\rm ref}=\max_{m,z,i}|\At_m(z,\omega_i)|^2.
\end{equation}
The fixed spectral support is constructed by taking the union of the frequency sets selected at all analyzed propagation distances,
\begin{equation}
	\mathcal F_{\rm fix}(I_{\rm th})=
	\bigcup_{z\in\mathcal Z}\mathcal F_{\rm var}(z;I_{\rm th}),
	\label{eq:fixed}
\end{equation}
where
\[
\mathcal Z=\{z_n\}_{n=0}^{N_z},
\qquad 0\leq z_n\leq z_{\rm max}
\]
denotes the set of propagation distances included in the analysis, with $N_z+1$ being the number of distances considered.

A graphical representation of the fixed spectral support is shown in Fig. \ref{fig:fix}, where a maximum spectral envelope ($I_{\rm env}(\omega_j) $) is defined by taking, at each frequency, $\omega_j$, the maximum ensemble-averaged spectral power attained over the analyzed propagation interval,
\begin{equation}
	I_{\rm env}(\omega_j)=\max_{z\in\mathcal Z}I(z,\omega_j).
	\label{eq:envelope}
\end{equation}
The fixed spectral support is then determined by selecting the frequency components for which the maximum spectral envelope exceeds the threshold $I_{\rm th}I_{\rm ref}$. Accordingly, Eq. (\ref{eq:fixed}) can be equivalently expressed as
\begin{equation}
	\mathcal F_{\rm fix}(I_{\rm th})=
	\left\{j:I_{\rm env}(\omega_j)>I_{\rm th}I_{\rm ref}\right\}.
	\label{eq:fixedenv}
\end{equation}
By construction, increasing $I_{\mathrm{th}}$ generates
a sequence of nested spectral supports, allowing us to
systematically examine the influence of progressively
more restrictive spectral selections on the ensemble
modal structure.

Unlike the propagation-dependent support, the fixed
support retains the same frequency components throughout
propagation, including those undergoing temporary
reductions in spectral power. Consequently, the evolution
of the eigenvalue distribution is examined within a
propagation-independent spectral space, allowing changes
in the ensemble modal structure to be distinguished
from those associated with a varying spectral selection.

\subsection{Normalized spectral correlation matrix}

The modal structure obtained from $W(z)$ reflects both
the distribution of spectral power and the statistical
correlations between complex spectral amplitudes.
To examine these correlations relative to the power
levels of the corresponding frequency components, we
introduce the normalized spectral correlation matrix \cite{genty_chapter_2016},
\begin{equation}
	G_{ij}(z)=\frac{W_{ij}(z)}
	{\sqrt{W_{ii}(z)W_{jj}(z)}},
	\label{eq:G}
\end{equation}
where the normalization is defined for frequencies with nonzero mean spectral power. In this representation, $G_{ij}$ measures the statistical correlation between two spectral components relative to their respective mean powers, allowing frequencies with different power levels to be compared on the same basis.

For nonzero diagonal elements of $W$, the normalization
preserves the rank of the spectral correlation matrix,
although it generally modifies its eigenvalue distribution.
Consequently, differences between the modal dimensions
obtained from $W$ and $G$ reflect differences in the
distribution of normalized eigenvalue weights rather
than in the algebraic rank of the matrices.

The diagonal elements satisfy $G_{ii}=1$, giving 
\begin{equation}
\operatorname{Tr}G=N_{\omega},
\label{traceG}
\end{equation}
where $N_{\omega}$ is the number of selected frequencies. Let $\lambda_k^{(G)}(z)\geq0$ denote the eigenvalues of $G$. The corresponding normalized eigenvalue weights are defined as
\begin{equation}
	p_k^{(G)}(z)=
	\frac{\lambda_k^{(G)}(z)}{\operatorname{Tr}G(z)}
	=\frac{\lambda_k^{(G)}(z)}{N_{\omega}},
	\qquad \sum_k p_k^{(G)}(z)=1.
	\label{eq:weightsG}
\end{equation}
These weights are used to calculate the Shannon entropy, $S_G$, and the effective number of modes, $\Keff^{(G)}$, in analogy with Eqs.~(\ref{eq:entropy}) and (\ref{eq:keff}). As in Eq. (\ref{eqshannon}), the normalized Shannon entropy is
defined as $\tilde S_G(z)=S_G(z)/\ln M$.

Although the statistical diagnostics obtained from $W$
and $G$ are defined in an analogous manner, their physical
interpretations differ. In contrast to $W$, all retained
frequency components contribute equally to the diagonal
of $G$, regardless of their spectral power. Consequently,
even weakly populated spectral components can contribute
substantially to the resulting modal distribution.
The comparison between these two representations allows
us to examine complementary aspects of the statistical
organization of the ensemble, while retaining $W$ as
the primary diagnostic of its power-weighted coherent-mode
structure.

\section{From ordered spectral fields to a high-dimensional ensemble\label{sec6}}

The numerical conditions adopted in Secs. \ref{model1} and \ref{single1} are retained throughout the present analysis, including the physical parameters, initial temporal profile, and propagation conditions.

The two ensembles introduced in Sec. \ref{ensemble1} exhibit very
similar statistical behavior under lossless propagation
conditions, not only in the evolution of the normalized
spectral phase-correlation length but also in the
statistical diagnostics introduced in Sec. V.
Accordingly, throughout this section, we present the
results obtained for the ensemble constructed by
introducing small variations in the initial carrier
frequency.

\subsection{The correlation matrix $W_{ij}(z)$}

\begin{figure}[t]
	\centerline{\includegraphics[width=0.43\textwidth]{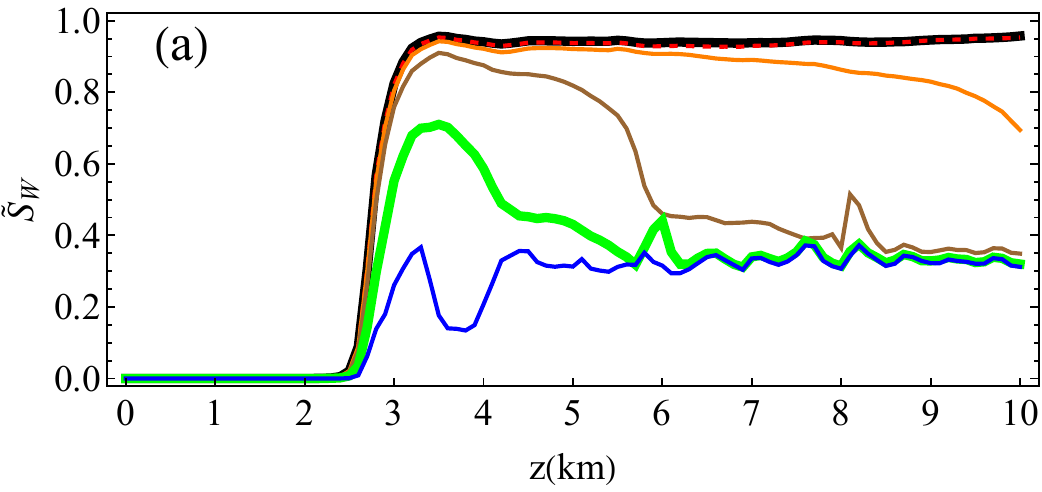}}
	\centerline{\includegraphics[width=0.43\textwidth]{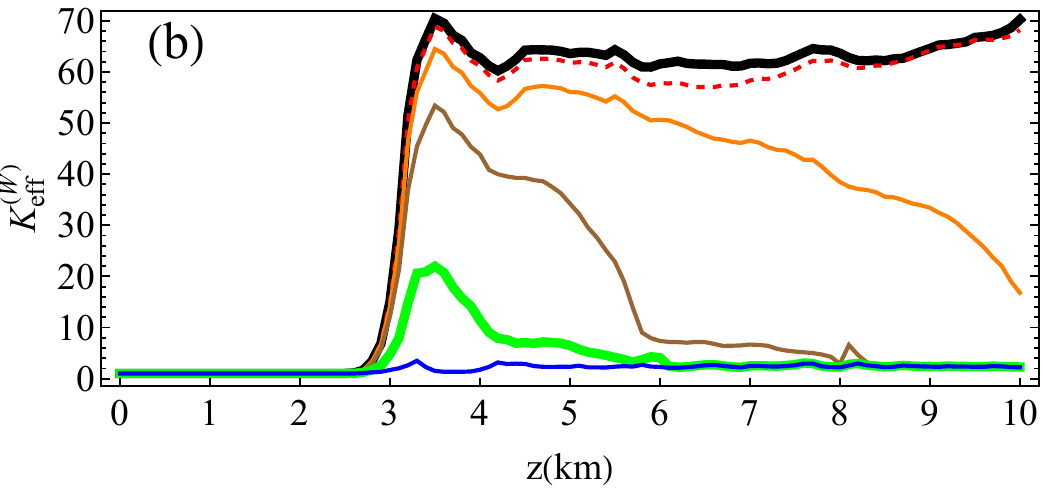}}
	\caption{(a) Evolution of the normalized Shannon eigenvalue entropy 
		$\tilde S_W(z)$  and (b) the 
		effective number of modes $K^{(W)}_{\mathrm{eff}}(z)$, calculated using fixed spectral 
		support six intensity thresholds: $I_{\mathrm{th}}=10^{-10}$ (solid black lines), $10^{-3}$ (dashed red lines), $4\times10^{-3}$ (solid orange lines), $10^{-2}$ (solid brown lines), $1.65\times10^{-2}$ (solid green lines), and $2\times10^{-2}$ (solid blue lines).}\label{fig:entropy}
\end{figure}

We first consider the spectral correlation matrix $W_{ij}(z)$ constructed using the fixed spectral support $\mathcal F_{\rm fix}(I_{\rm th})$ [defined in Eq. (\ref{eq:fixed})]. Given the intensity-dependent nature of the nonlinear dynamics, we investigate how the statistical properties of the ensemble change as the analysis is progressively restricted to 
spectral components retained at higher intensity thresholds.

\subsubsection{Evolution of entropy and effective modal dimension \label{etnrropyevolution1}}

 Figure \ref{fig:entropy} shows the evolution of the normalized Shannon entropy $\tilde S_W(z)$ [see Eq. (\ref{eqshannon})] and the effective number of modes $K^{(W)}_{\mathrm{eff}}(z)$ [see Eq. (\ref{eq:keff})] for six intensity thresholds: $I_{\mathrm{th}}=10^{-10}$ (solid black lines), $10^{-3}$ (dashed red lines), $4\times10^{-3}$ (solid orange lines), $10^{-2}$ (solid brown lines), $1.65\times10^{-2}$ (solid green lines), and $2\times10^{-2}$ (solid blue lines).

As discussed in Sec. \ref{ensemble1}, the realizations constituting the ensemble initially exhibit nearly identical complex spectral amplitudes. Consequently, the spectral correlation matrix is close to rank one, with the normalized entropy close to zero and the effective number of modes close to unity. These values persist during the initial stage of propagation, until a rapid increase in both quantities occurs at $z\simeq 2.5$ km, reflecting a redistribution of spectral weight among a larger number of coherent modes and the corresponding loss of ensemble spectral coherence. Remarkably, although the onset of this process is nearly independent of the selected intensity threshold, its subsequent evolution exhibits a strong dependence on the spectral support.

For the two lowest intensity thresholds, $I_{\mathrm{th}}=10^{-10}$ and $10^{-3}$, the entropy [Fig. \ref{fig:entropy}(a)] rapidly approaches a nearly stationary value of $\tilde S_W\simeq 0.94$, with only minor fluctuations over the remaining propagation distance. Despite the seven-order-of-magnitude difference between these thresholds, the corresponding curves are almost indistinguishable. This result indicates that the inclusion of extremely weak spectral components has little influence on the entropy evolution and, therefore, that the emergence of the high-entropy regime is not an artifact of retaining such components in the construction of the spectral correlation matrix.

As the intensity threshold is further increased, the entropy exhibits a progressive departure from this nearly stationary high-entropy regime. For $I_{\mathrm{th}}=4\times10^{-3}$, the initial entropy growth closely follows that observed for the two lowest thresholds. However, instead of remaining nearly constant, the entropy gradually decreases, reaching a value of approximately $0.7$ at the end of the propagation interval. This tendency becomes more pronounced for $I_{\mathrm{th}}=10^{-2}$, for which the entropy initially reaches a maximum of approximately $0.9$, followed by a gradual decrease and a relatively abrupt reduction around $z\simeq 5.8$ km. Beyond this distance, the entropy continues to decrease, eventually approaching the values obtained for the two highest thresholds.

For $I_{\mathrm{th}}=1.65\times10^{-2}$, the entropy reaches a maximum of approximately $0.7$ at $z\simeq 3.5$ km, followed by a gradual decrease. For $I_{\mathrm{th}}=2\times10^{-2}$, the initial entropy growth is considerably weaker and is followed by a pronounced minimum around $z\simeq 3.7$ km. Despite their different transient evolution, both curves approach a common, nearly stationary regime beyond $z\simeq 6$ km, characterized by entropy values fluctuating around $0.33$. The intermediate thresholds thus reveal that increasing $I_{\mathrm{th}}$ affects not only the maximum entropy attained but also the persistence of the high-entropy regime during propagation.

The evolution of the effective number of modes, shown in Fig. \ref{fig:entropy}(b), is consistent with the entropy results while providing a more direct characterization of the effective modal dimension of the ensemble. For the two lowest intensity thresholds, $K^{(W)}_{\mathrm{eff}}(z)$ rapidly increases to approximately 70, subsequently fluctuating between 60 and 70 for $I_{\mathrm{th}}=10^{-10}$ and taking slightly lower values for $I_{\mathrm{th}}=10^{-3}$. For $I_{\mathrm{th}}=4\times10^{-3}$, the effective number of modes initially reaches comparable values but subsequently exhibits a sustained decrease, reaching approximately 17 at the end of the propagation interval. This reduction becomes more pronounced for $I_{\mathrm{th}}=10^{-2}$, for which $K^{(W)}_{\mathrm{eff}}(z)$ reaches a maximum of approximately 53 before decreasing to values below 10 around $z\simeq 6$ km.

For the two highest intensity thresholds, the effective modal dimension is substantially smaller. In particular, for $I_{\mathrm{th}}=1.65\times10^{-2}$, the effective number of modes reaches a maximum of approximately 22 before gradually decreasing, whereas for $I_{\mathrm{th}}=2\times10^{-2}$, it remains below approximately 4 throughout propagation. Beyond $z\simeq 6$ km, both curves fluctuate around values of 2–3, indicating that the spectral weight is predominantly concentrated in a few coherent modes. The curve corresponding to $I_{\mathrm{th}}=10^{-2}$ eventually approaches this same regime.

To assess the influence of ensemble size on the observed modal evolution, we also compared the results obtained with 100 realizations with those obtained using a subset of 50 realizations.
Both ensembles exhibit nearly identical onset distances for the rapid increase in entropy and effective modal dimension, as well as similar qualitative features in their subsequent evolution.
While the normalized Shannon entropy reaches comparable values for both ensemble sizes, the effective number of modes increases with the number of realizations. These results indicate that the emergence of a multimode spectral ensemble and the characteristic features of its subsequent evolution are robust with respect to the ensemble sizes considered, whereas the absolute effective
modal dimension remains sensitive to the number of realizations. The present analysis therefore focuses on the evolution and redistribution of spectral weight among coherent modes rather
than on establishing a limiting modal dimension for asymptotically large ensembles.

\subsubsection{Threshold dependence and robustness of modal diversity}

The evolution of $\tilde S_W(z)$ [Fig. \ref{fig:entropy}(a)]
and $K^{(W)}_{\mathrm{eff}}(z)$ [Fig. \ref{fig:entropy}(b)]
reveals a pronounced dependence of the ensemble modal
structure on the selected intensity threshold.
Remarkably, increasing the threshold by seven orders
of magnitude, from $10^{-10}$ to $10^{-3}$, produces
only minor changes in both statistical quantities.
In contrast, a further increase by a factor of 20
leads to a substantial reduction in entropy and a
decrease of more than one order of magnitude in the
effective number of modes. The intermediate thresholds
reveal a gradual transition between these two statistical
regimes, with progressively lower maximum effective
modal dimensions and a reduced persistence of the
high-entropy regime. These observations suggest that
the modal diversity associated with broader spectral
supports coexists with an increasing concentration
of spectral weight among a few coherent modes as
the spectral support becomes more restrictive.

Comparison with the evolution of the spectral centroid [Fig. \ref{f01}(c)] 
suggests that the progressive reduction in $\tilde S_W(z)$ and 
$K^{(W)}_{\mathrm{eff}}(z)$ observed for intermediate intensity thresholds, in Figs. \ref{fig:entropy}(a) and \ref{fig:entropy}(b), 
may be related to the changing balance between dispersive and nonlinear 
effects. Indeed, as the spectrum undergoes a Raman-induced redshift, 
it moves toward regions of weaker effective normal GVD, as can be seen 
from Fig. \ref{f00}. As propagation proceeds, the redistribution of spectral
power toward longer wavelengths is accompanied by an
increasing concentration of spectral weight among fewer
coherent modes within the more restrictive spectral
supports. In contrast, the 
relatively stable values of $\tilde S_W(z)$ and 
$K^{(W)}_{\mathrm{eff}}(z)$ obtained for the two lowest intensity 
thresholds suggest that weaker spectral components play an important 
role in sustaining a high-dimensional modal structure throughout the 
spectral evolution. These results indicate that the redistribution of 
spectral power does not necessarily entail an overall reduction in 
ensemble modal diversity, but rather that its impact on the modal 
structure depends on the spectral support considered.

This observation raises the possibility that the weaker spectral components constitute a persistent reservoir of modal diversity, counterbalancing the increasing modal concentration in the more intense spectral regions. It remains to be established, however, to what extent this statistical robustness arises from the collective spectral weight of the weaker components or reflects weaker correlations involving these components across the ensemble.

\subsubsection{Spectral weight distribution among coherent modes}

\begin{figure}[t]
	\centerline{\includegraphics[width=0.45\textwidth]{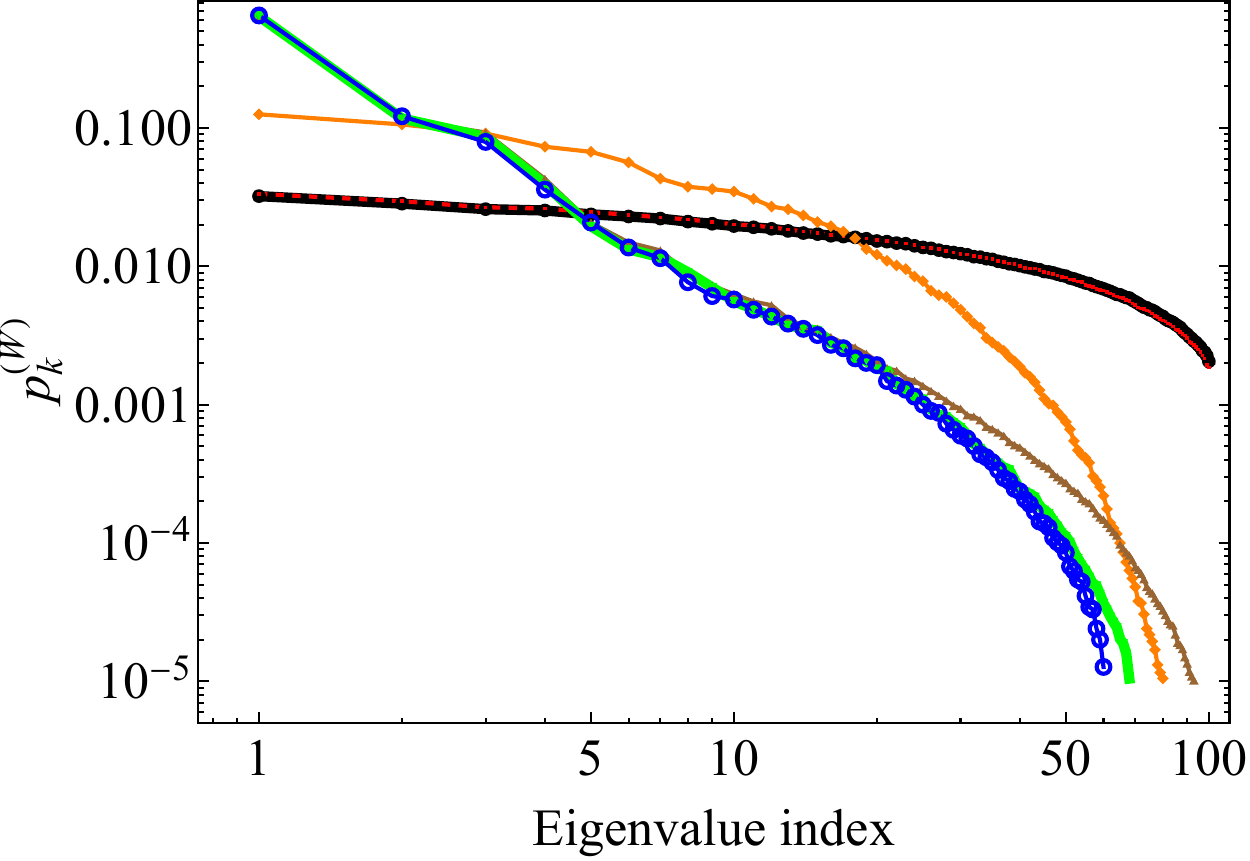}}
	\caption{Normalized eigenvalue distributions $p_k^{(W)}$ of the spectral correlation matrix $W_{ij}(z)$ at $z=10$ km, arranged in decreasing order, for fixed spectral supports with intensity thresholds $I_{\mathrm{th}}=10^{-10}$ (black), $10^{-3}$ (red dashed), $4\times10^{-3}$ (orange), $10^{-2}$ (brown), $1.65\times10^{-2}$ (green), and $2\times10^{-2}$ (blue). Both axes are displayed on logarithmic scales.}\label{fig:eigenvalues}
\end{figure}

Further insight into the threshold-dependent behavior of the entropy and the effective number of modes can be gained by examining the normalized eigenvalue distributions of the spectral correlation matrix at $z=10$ km, shown in Fig. \ref{fig:eigenvalues}. For the two lowest intensity thresholds, the distributions are nearly indistinguishable and exhibit a relatively weak decay with the eigenvalue index, indicating that the spectral weight is distributed among a large number of coherent modes. The distribution corresponding to $I_{\mathrm{th}}=4\times10^{-3}$ exhibits an intermediate behavior, with a greater concentration of spectral weight among the leading modes. For the three highest intensity thresholds, the distributions become remarkably similar, with approximately two-thirds of the total spectral weight concentrated in the dominant coherent mode. Thus, as the intensity threshold increases, the modal structure at the end of the propagation interval changes from a broad distribution of spectral weight among many coherent modes to one dominated by a single mode, providing a direct interpretation of the corresponding reduction in entropy and effective number of modes.

These results lend further support to the interpretation that weaker spectral components play an important role in sustaining the high-dimensional modal structure of the ensemble. Their inclusion is associated with a broader distribution
of normalized eigenvalue weights, reflecting the greater
modal diversity of the ensemble. This observation is consistent with the hypothesis that weaker spectral components constitute a persistent reservoir of modal diversity, counterbalancing the tendency toward modal concentration within the more intense spectral regions.

Since the eigenvalue distribution of $W_{ij}(z)$ depends on both the spectral intensity distribution and the correlations between spectral components, the preceding results do not establish the relative influence of these two factors on the observed modal structure. Further insight can be gained by removing the spectral intensity weighting, as discussed in the following subsection.

\subsection{The normalized spectral correlation matrix $G_{ij}(z)$}

\begin{figure}[t]
	\centerline{\includegraphics[width=0.45\textwidth]{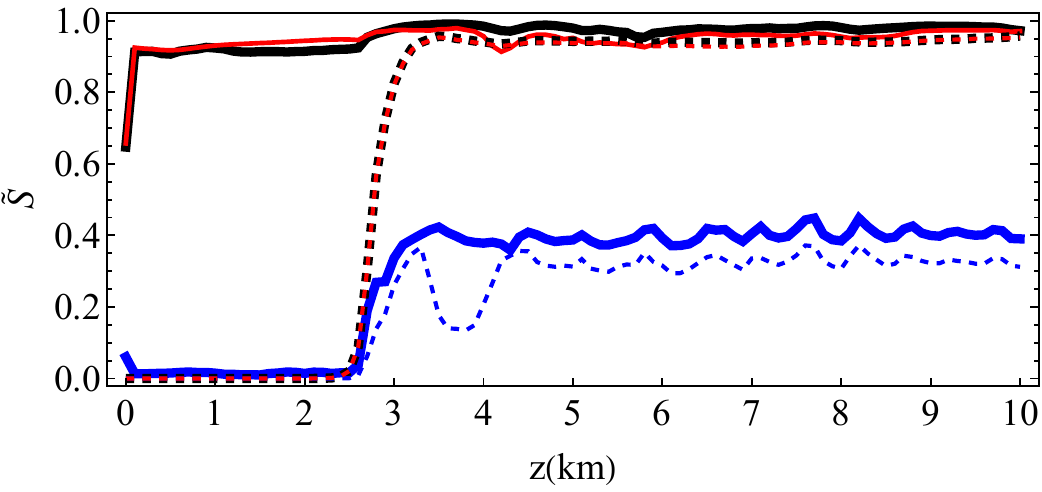}}
	\caption{Evolution of the normalized Shannon entropy calculated from the spectral correlation matrix $W_{ij}(z)$ (dashed lines) and the normalized spectral correlation matrix $G_{ij}(z)$ (solid lines) for fixed spectral supports with intensity thresholds $I_{\mathrm{th}}=10^{-10}$ (black lines), $10^{-3}$ (red lines), and $2\times10^{-2}$ (blue lines).}\label{fig:entropycomparison}
\end{figure}

Unlike $W_{ij}(z)$, the normalized spectral correlation matrix $G_{ij}(z)$ [defined in Eq. \ref{eq:G}] assigns equal diagonal weight to all retained frequency components, irrespective of their mean spectral intensity. This normalization allows us to investigate whether the persistence of a high-dimensional modal structure observed for broader spectral supports is primarily associated with the collective spectral weight of the weaker components or with the underlying normalized spectral correlations. To this end, Fig. \ref{fig:entropycomparison} compares the evolution of $\tilde S_G(z)$ (solid lines) and $\tilde S_W(z)$ (dashed lines) for three representative intensity thresholds: $I_{\mathrm{th}}=10^{-10}$, $10^{-3}$, and $2\times10^{-2}$.

A pronounced difference between the two matrices is observed during the initial stage of propagation for the two lowest intensity thresholds. While $\tilde S_W(z)$ remains close to zero, $\tilde S_G(z)$ rapidly reaches values around $0.91$. Remarkably, despite the seven-order-of-magnitude difference between these thresholds, the corresponding entropy curves exhibit nearly identical behavior. In contrast, for the highest intensity threshold, both entropies remain close to zero. These observations indicate that the high initial entropy obtained from $G_{ij}(z)$ is closely associated with the additional frequency components retained at lower thresholds. However, the physical significance of this behavior requires particular attention, as discussed below.

Despite these differences, a change in the entropy evolution is observed around $z\simeq2.5$ km for both matrices and all three intensity thresholds. For the two lowest thresholds, the entropy calculated from $G_{ij}(z)$ increases further, approaching unity, while that calculated from $W_{ij}(z)$ exhibits an abrupt transition from nearly zero to approximately $0.94$. This behavior suggests that the development of the phase-disordered spectral state is associated not only with changes in the normalized spectral correlations but also with a substantial redistribution of spectral weight among coherent modes.

During subsequent propagation, the entropy calculated from $G_{ij}(z)$ remains slightly higher than its counterpart calculated from $W_{ij}(z)$ for all three thresholds. More importantly, the pronounced difference between the lower and higher intensity thresholds persists after removing the spectral intensity weighting. This result indicates that the threshold-dependent behavior previously observed for $W_{ij}(z)$ cannot be attributed solely to the spectral intensity distribution but also reflects differences in the underlying normalized correlation structure. In particular, the persistence of high entropy for the broader spectral supports suggests that the role of the weaker spectral components in sustaining modal diversity extends beyond their collective contribution to the spectral power. Their inclusion appears to introduce additional modal degrees of freedom associated with the normalized spectral correlation structure of the ensemble.

The relatively high values of $\tilde S_G(z)$ observed in Fig. \ref*{fig:entropycomparison} during the initial stage of propagation for the two lowest intensity thresholds deserve particular attention. At this stage, the mean spectral intensities of a substantial fraction of the retained frequency components may be comparable to the numerical noise floor. Under these conditions, the normalization procedure may enhance the contribution of numerical fluctuations to the eigenvalue distribution and, consequently, affect the resulting entropy. To assess the relevance of this effect, we introduce the spectral occupation fraction
\begin{equation}
	\eta_{\epsilon}(z)=
	\frac{1}{N_\omega}
	\sum_{i=1}^{N_\omega}
	\Theta\left[
	\frac{W_{ii}(z)}{\max_j W_{jj}(z)}
	-\epsilon
	\right],
	\label{eq:occupation}
\end{equation}
where $\Theta$ denotes the Heaviside step function, $N_\omega$ is the number of frequency components belonging to the fixed spectral support, and $\epsilon$ is a prescribed relative intensity threshold. This quantity measures the fraction of retained frequency components whose mean spectral intensities exceed $\epsilon$ times the maximum mean spectral intensity at a given propagation distance. Thus, $\eta_{\epsilon}(z)=1$ indicates that all retained frequency components satisfy this criterion, whereas $\eta_{\epsilon}(z)<1$ indicates that only a fraction does so.  We notice that 
$\epsilon$ is introduced solely for diagnostic purposes and does not modify the fixed spectral support or the correlation matrices. 

\begin{figure}[t]
	\centerline{\includegraphics[width=0.45\textwidth]{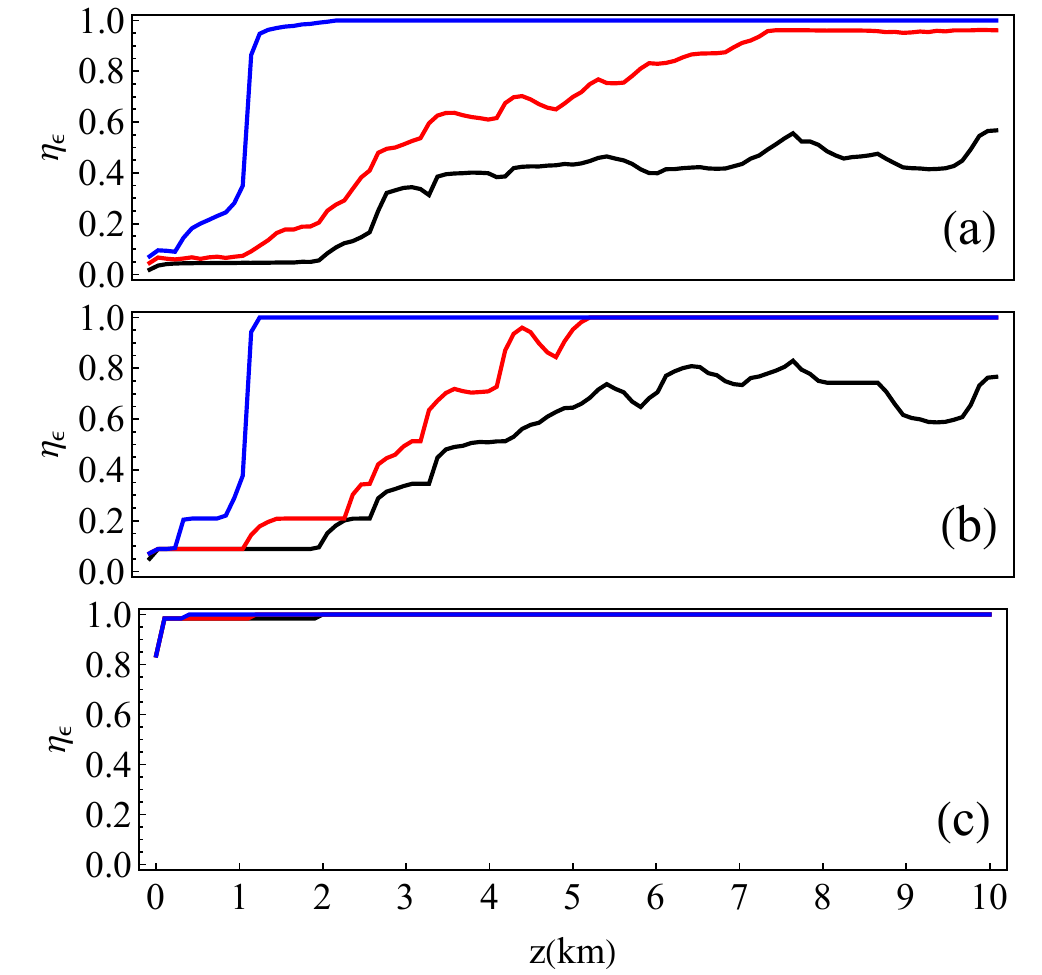}}
	\caption{(Color online) Evolution of the spectral occupation fraction $\eta_{\epsilon}(z)$ [defined in Eq. (\ref{eq:occupation})] for relative intensity thresholds $\epsilon=10^{-6}$ (black lines), $10^{-10}$ (red lines), and $10^{-14}$ (blue lines). Panels (a), (b), and (c) correspond to fixed spectral supports defined by $I_{\mathrm{th}}=10^{-10}$, $10^{-3}$, and $2\times10^{-2}$, respectively.} 
	\label{fig:occupation}
\end{figure}

Figure \ref{fig:occupation} shows the evolution of the spectral occupation fraction $\eta_{\epsilon}(z)$ for the same three fixed spectral supports considered in Fig. \ref{fig:entropycomparison} and for values of $\epsilon$ spanning several orders of magnitude. For the two lowest intensity thresholds, $I_{\mathrm{th}}=10^{-10}$ and $10^{-3}$, the spectral occupation fraction exhibits a qualitatively similar behavior. During the initial stage of propagation, only a small fraction of the retained frequency components exhibits appreciable spectral intensity. As the spectrum broadens, the occupation fraction increases, rapidly approaching unity for $\epsilon=10^{-14}$, whereas for $\epsilon=10^{-10}$ this occurs over a considerably longer propagation interval. For $\epsilon=10^{-6}$, the occupation fraction also increases substantially but remains below unity throughout propagation. In contrast, for $I_{\mathrm{th}}=2\times10^{-2}$, a considerably larger fraction of the fixed spectral support is already occupied by relatively intense spectral components at $z=0$, and $\eta_{\epsilon}(z)$ rapidly approaches unity for all three values of $\epsilon$ considered.

These observations provide a possible explanation for the contrasting behavior of $\tilde S_W(z)$ and $\tilde S_G(z)$ during the initial stage of propagation. For the two lowest intensity thresholds, the presence of a large number of extremely weak spectral components makes $G_{ij}(z)$ particularly sensitive to numerical fluctuations, whereas their contribution to the eigenvalue distribution of $W_{ij}(z)$ is expected to be negligible. This effect may account, at least in part, for the relatively high initial values of $\tilde S_G(z)$. As propagation proceeds, the substantial increase in spectral occupation suggests that the potential influence of numerical fluctuations associated with extremely weak spectral components becomes progressively less significant. For the highest intensity threshold, the substantially larger initial spectral occupation fraction is consistent with the much closer agreement between the two entropy curves.

Of particular interest is the behavior after the formation of the PDSS. Although the spectral occupation fraction approaches unity for sufficiently small values of $\epsilon$ in all three cases, the entropy obtained from $G_{ij}(z)$ remains substantially higher for the two lowest intensity thresholds than for the highest one. While the spectral occupation fraction does not by itself establish the numerical accuracy of the normalized spectral correlations, its evolution supports a physical interpretation of the entropy differences observed at longer propagation distances.

The persistence of these differences after removing the spectral intensity weighting lends further support to the hypothesis that the weaker spectral components constitute a persistent reservoir of modal diversity. In particular, it suggests that their role in sustaining the high-dimensional modal structure of the ensemble is not merely a consequence of their collective spectral weight but is also associated with the underlying normalized spectral correlations. Taken together, the results obtained from $W_{ij}(z)$ and $G_{ij}(z)$ point toward a heterogeneous statistical organization of the PDSS, in which the increasing modal concentration within the more intense spectral regions coexists with a remarkably robust modal diversity when broader spectral supports are considered, despite the continued redistribution of spectral power associated with successive Raman-driven spectral jumps toward regions of weaker effective normal GVD.

\begin{figure}[t]
	\centerline{\includegraphics[width=0.45\textwidth]{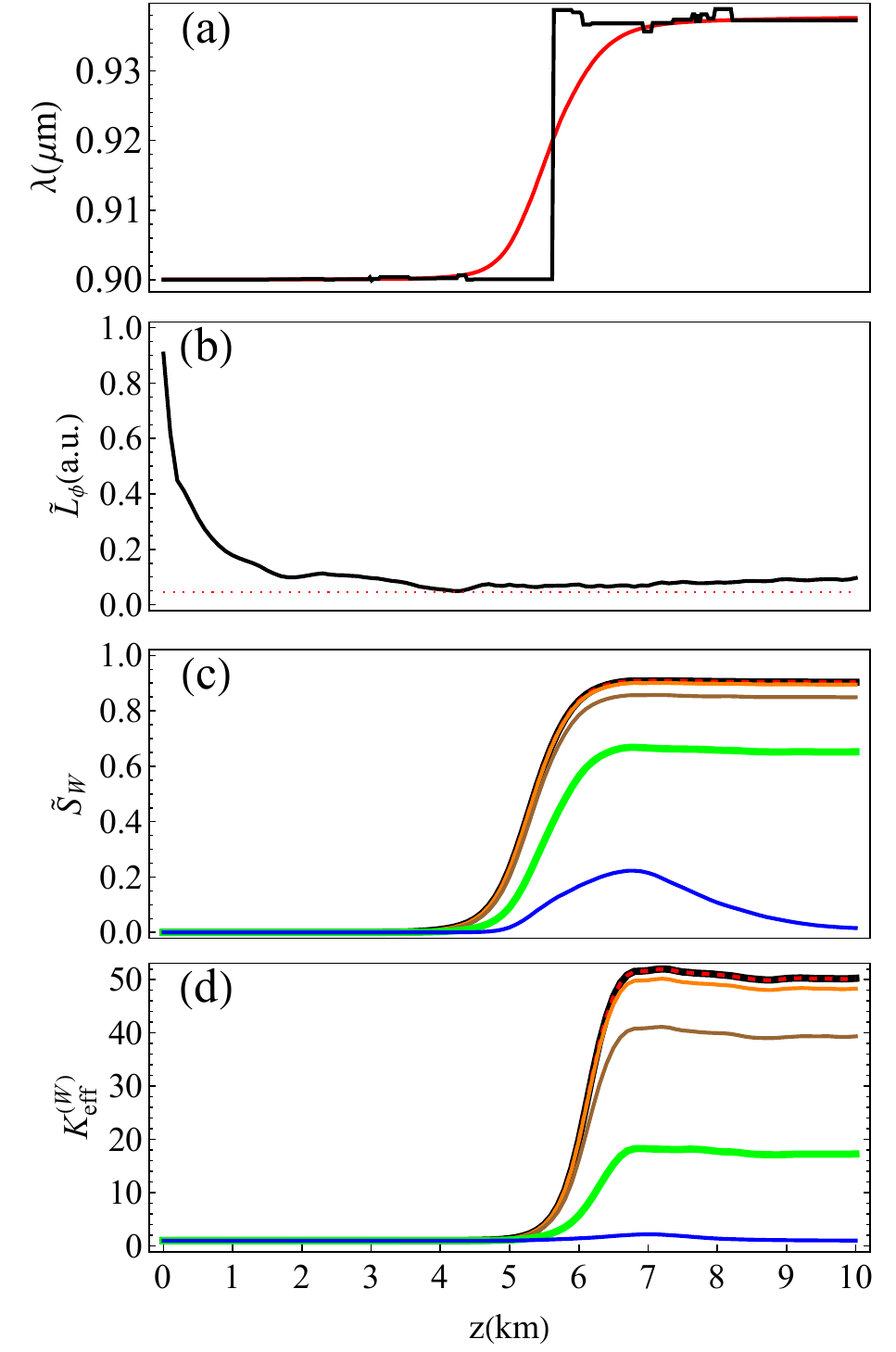}}
	\caption{(Color online) Evolution of the spectral and statistical properties of the ensemble in the presence of frequency-dependent fiber attenuation. (a) Spectral centroid (red line) and wavelength of the spectral maximum (black line). (b) Normalized spectral phase-correlation length $\tilde L_\phi(z)$. Figs. (a) and (b) correspond to a representative realization.
		(c) Normalized Shannon eigenvalue entropy $\tilde S_W(z)$ and (d) effective number of modes $K^{(W)}_{\mathrm{eff}}(z)$ for fixed spectral supports with intensity thresholds $I_{\mathrm{th}}=10^{-10}$ (black), $10^{-3}$ (dashed red), $4\times10^{-3}$ (orange), $10^{-2}$ (brown), $1.65\times10^{-2}$ (green), and $2\times10^{-2}$ (blue). The fixed spectral supports are identical to those employed in the lossless case.} 
	\label{fig:loss1}
\end{figure}

\subsection{Influence of optical losses on the ensemble modal structure}

The preceding analysis has been restricted to lossless propagation conditions [$\widehat{\alpha}=0$ in Eq. (\ref{eq1})], allowing us to characterize the emergence and statistical organization of the PDSS without the additional influence of optical attenuation. Of particular interest is the robustness of the high-dimensional modal structure associated with broader spectral supports and the possible role of weaker spectral components in sustaining modal diversity. Since frequency-dependent optical losses, $\widehat{\alpha}(\omega)$, can modify both the nonlinear spectral evolution and the relative contributions of different spectral regions, it is natural to investigate to what extent the statistical properties identified under lossless conditions persist in the presence of attenuation.

To ensure a direct comparison between the statistical properties obtained under lossless and lossy propagation conditions, the fixed spectral supports $\mathcal F_{\rm fix}(I_{\rm th})$ previously determined for the lossless case are retained in the present analysis. Thus, for each intensity threshold, the spectral correlation matrix is constructed using the same set of frequency components in both cases. This procedure ensures that differences in the evolution of $\tilde S_W(z)$ and $K^{(W)}_{\mathrm{eff}}(z)$ reflect the influence of attenuation on the ensemble dynamics rather than changes in the selected spectral support.

Figure \ref{fig:loss1} shows the results obtained by incorporating the frequency-dependent attenuation coefficient $\widehat{\alpha}(\omega)$ characteristic of standard silica optical fibers (see Appendix \ref{app1}). Within the wavelength range of interest, the attenuation decreases monotonically with increasing wavelength. Thus, although the Raman-driven spectral displacement occurs toward spectral regions characterized by progressively lower attenuation, the overall reduction in optical power weakens the nonlinear processes responsible for spectral redistribution. As shown in Figs. \ref{fig:loss1}(a) and \ref{fig:loss1}(b), attenuation limits the Raman-driven spectral displacement and delays the formation of the PDSS. The normalized phase-correlation length reaches its minimum at $z\simeq4.3$ km, compared with $z\simeq2.5$ km under lossless propagation conditions, while the spectral centroid and spectral maximum eventually approach a nearly stationary wavelength of approximately $0.938\,\mu$m.

Despite the presence of attenuation, the emergence of a high-dimensional modal structure is preserved for the two lowest intensity thresholds [Figs. \ref{fig:loss1}(c) and \ref{fig:loss1}(d)]. The normalized entropy approaches a nearly stationary value of approximately $0.91$, slightly below that obtained in the lossless case, while the effective number of modes fluctuates around 50. More pronounced differences are observed for the intermediate intensity thresholds, for which the sustained reduction in entropy and effective modal dimension observed under lossless conditions is largely suppressed. For the highest intensity threshold, however, the entropy progressively decreases after reaching its maximum, and the effective number of modes approaches unity.

The behavior observed for intermediate intensity thresholds lends further support to the interpretation that the progressive modal concentration identified under lossless conditions is associated with successive  Raman-driven spectral jumps toward regions
of weaker effective normal GVD. By limiting this spectral evolution, attenuation appears to favor the persistence of modal diversity within these spectral supports. Overall, these results extend the robustness of the PDSS previously established from a single-realization perspective to its ensemble modal structure.

\begin{figure}[t]
	\centerline{\includegraphics[width=0.45\textwidth]{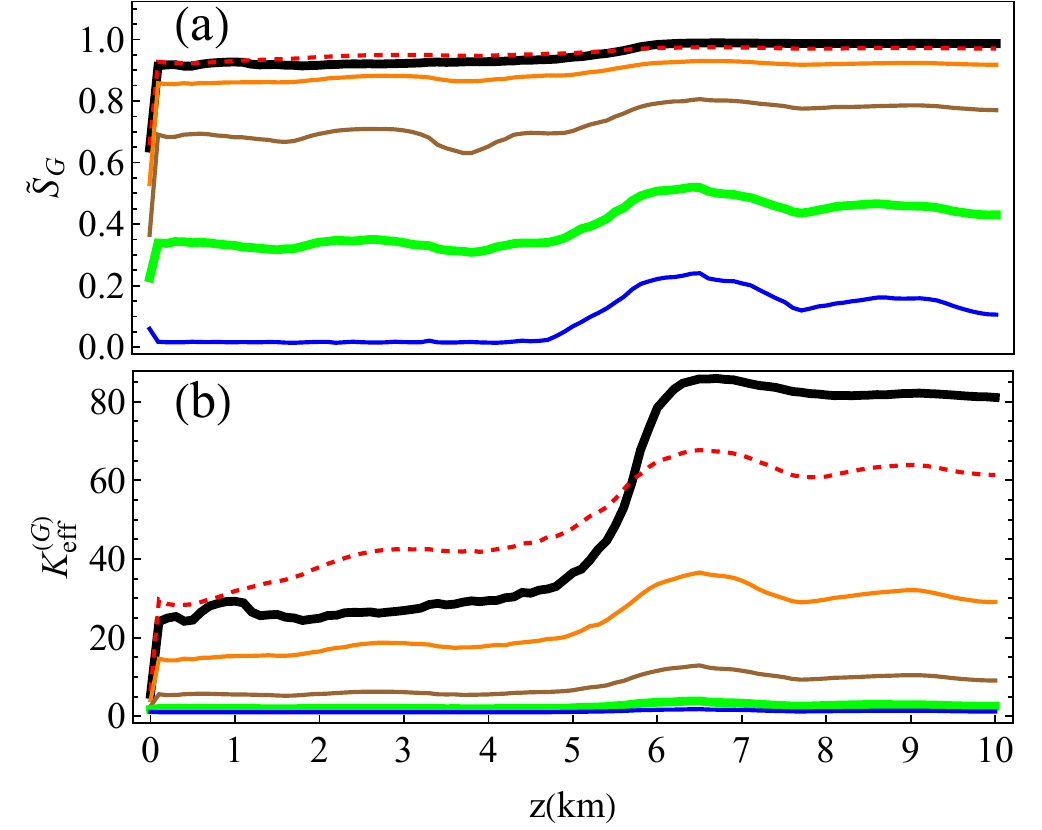}}
	\caption{(Color online) Evolution of (a) the normalized Shannon eigenvalue entropy $\tilde S_G(z)$ and (b) the effective number of modes $K^{(G)}_{\mathrm{eff}}(z)$ obtained from the normalized spectral correlation matrix $G_{ij}(z)$ in the presence of frequency-dependent fiber attenuation. The results correspond to fixed spectral supports with intensity thresholds $I_{\mathrm{th}}=10^{-10}$ (black), $10^{-3}$ (dashed red), $4\times10^{-3}$ (orange), $10^{-2}$ (brown), $1.65\times10^{-2}$ (green), and $2\times10^{-2}$ (blue). The fixed spectral supports are identical to those employed in the lossless case.} 
	\label{fig:loss2}
\end{figure}

Figure \ref{fig:loss2} shows the evolution of $\tilde S_G(z)$ and $K^{(G)}_{\mathrm{eff}}(z)$ in the presence of wavelength-dependent attenuation. As in the lossless case, the pronounced dependence of the modal statistics on the selected intensity threshold persists after removing the spectral intensity weighting. Remarkably, although the entropy curves corresponding to the two lowest intensity thresholds remain nearly indistinguishable, appreciable differences emerge in the effective number of modes, particularly beyond $z\simeq6$ km, where $K^{(G)}_{\mathrm{eff}}(z)$ approaches values of approximately 80 and 65 for $I_{\mathrm{th}}=10^{-10}$ and $10^{-3}$, respectively.

Comparison with the results obtained from $W_{ij}(z)$ [Fig. \ref{fig:loss1}] reveals a contrasting influence of spectral intensity weighting on the effective modal dimension. While removing this weighting enhances modal diversity for the two lowest intensity thresholds, it produces the opposite effect for intermediate thresholds. This behavior indicates that spectral intensity weighting can either favor modal diversity or modal concentration, depending on the selected spectral support. Furthermore, the persistence of pronounced differences between the broader and more restrictive spectral supports suggests that the heterogeneous statistical organization identified under lossless propagation conditions is preserved in the presence of attenuation.

Since attenuation limits spectral broadening, the fixed spectral supports inherited from the lossless case may contain a substantial fraction of weak spectral components throughout propagation. Consequently, the potential influence of numerical fluctuations on the modal statistics derived from $G_{ij}(z)$ should also be taken into consideration.

\begin{figure}[t]
	\centerline{\includegraphics[width=0.45\textwidth]{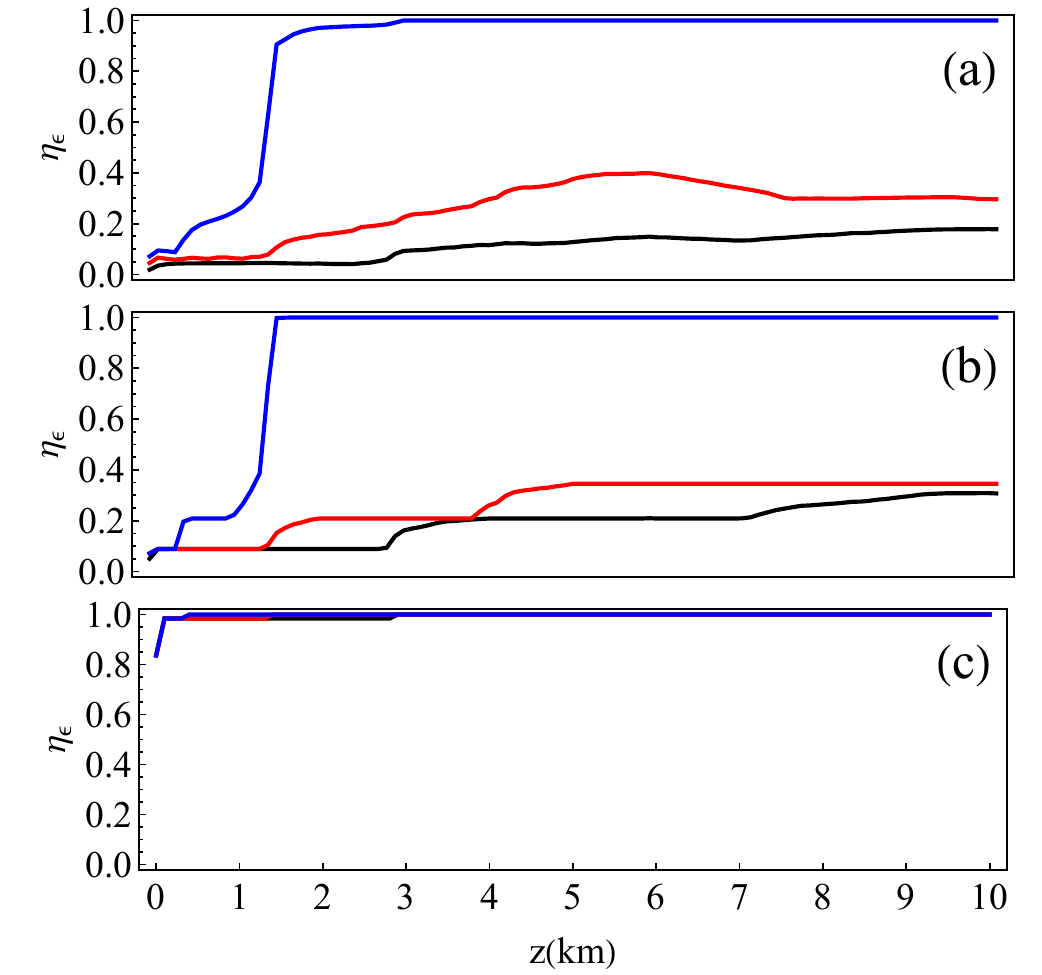}}
	\caption{(Color online) Evolution of the spectral occupation fraction $\eta_{\epsilon}(z)$ in the presence of wavelength-dependent fiber attenuation for relative intensity thresholds $\epsilon=10^{-6}$ (black lines), $10^{-10}$ (red lines), and $10^{-14}$ (blue lines). Panels (a), (b), and (c) correspond to fixed spectral supports defined by $I_{\mathrm{th}}=10^{-10}$, $10^{-3}$, and $2\times10^{-2}$, respectively. The fixed spectral supports are identical to those employed in the lossless case.} 
	\label{fig:occupationLoss}
\end{figure}

Figure \ref{fig:occupationLoss} shows the evolution of the spectral occupation fraction $\eta_{\epsilon}(z)$ in the presence of wavelength-dependent attenuation. Comparison with the lossless case [Fig. \ref{fig:occupation}] reveals a substantial reduction in spectral occupation for the two lowest intensity thresholds, particularly for $\epsilon=10^{-6}$ and $10^{-10}$. Although $\eta_{\epsilon}(z)$ rapidly approaches unity for $\epsilon=10^{-14}$, a considerable fraction of the retained frequency components remains extremely weak throughout propagation. This behavior is consistent with the attenuation-induced limitation of Raman-driven spectral broadening. In contrast, for the highest intensity threshold, the evolution of the spectral occupation fraction remains qualitatively similar to that observed under lossless conditions.

These observations highlight an important difference between the lossless and lossy propagation regimes. In the presence of attenuation, a substantial fraction of the retained frequency components remains weak even at longer propagation distances. Although these components contribute little to the total spectral power, they receive equal diagonal weight in the normalized spectral correlation matrix. Consequently, the modal statistics derived from $G_{ij}(z)$ are more sensitive to the properties of these weak spectral components, including potential numerical fluctuations, than those derived from $W_{ij}(z)$.

\section{Summary and Conclusions}

In this work, we have investigated the relationship between the deterministic formation of phase-disordered spectral states (PDSS) and the evolution of ensemble spectral coherence in optical fibers. Ensembles of deterministic realizations with slightly different initial conditions were characterized through the coherent-mode decomposition of the spectral correlation matrix, using the Shannon entropy and the effective number of modes as complementary diagnostics.

The formation of PDSS is preceded by an approximately exponential amplification of the variability among realizations in the normalized spectral phase-correlation length. The similar behavior observed for ensembles generated by small variations in the initial carrier frequency and peak power suggests that this amplification is an intrinsic feature of the nonlinear dynamics. Moreover, the pronounced minimum of the normalized spectral phase-correlation length is accompanied by a rapid increase in entropy and the effective number of modes. Thus, the characteristic propagation distance associated with PDSS formation marks not only a reorganization of spectral phases within individual realizations but also the emergence of a high-dimensional ensemble modal structure with relatively persistent statistical properties despite the growing differences among the spectral fields of individual realizations.

A central finding is the pronounced dependence of the ensemble modal structure on the selected spectral support. While broader spectral supports exhibit persistent modal diversity, restricting the analysis to spectral components retained at higher intensity thresholds reveals an increasing concentration of spectral weight among a few coherent modes. Under lossless propagation conditions, this concentration appears to be associated with successive Raman-driven spectral jumps into regions of reduced effective GVD. The persistence of modal diversity over broader spectral supports suggests that weaker spectral components constitute a reservoir of modal diversity, counterbalancing modal concentration within the more intense spectral regions.

The analysis of the normalized spectral correlation matrix reveals that this heterogeneous statistical organization reflects not only the spectral intensity distribution but also differences in the underlying normalized spectral correlations. The spectral occupation fraction provides a complementary means of interpreting the modal statistics obtained from both correlation matrices, particularly when the selected spectral support contains a substantial fraction of extremely weak spectral components.

The inclusion of frequency-dependent optical attenuation demonstrates the robustness of the principal statistical features identified under lossless conditions. Although attenuation delays PDSS formation and limits Raman-driven spectral displacement, the emergence of a high-dimensional modal structure and the coexistence of distinct statistical regimes are preserved. Furthermore, by limiting successive spectral jumps, attenuation appears to favor the persistence of modal diversity within intermediate spectral supports.

The present results provide an interesting parallel with experimental observations of noise-like pulses in fiber lasers, where smooth averaged spectra may conceal substantial shot-to-shot fluctuations and reduced coherence \cite{runge_coherence_2013}. In contrast to those systems, the ensembles considered here consist of deterministic realizations that preserve strict temporal periodicity of the field envelope throughout propagation. A remarkable implication of our results is that neither strict temporal periodicity nor deterministic evolution prevents the emergence of a statistically complex ensemble modal structure. This highlights the distinction between temporal periodicity, spectral phase organization within individual realizations, and ensemble spectral coherence, demonstrating how complex, high-dimensional ensemble states can emerge through deterministic nonlinear dynamics without externally imposed stochastic perturbations.

\appendix

\section{Wavelength-dependent attenuation \label{app1}}

\begin{figure}[h]
	\centering
	\centerline{\includegraphics[width=0.4\textwidth]{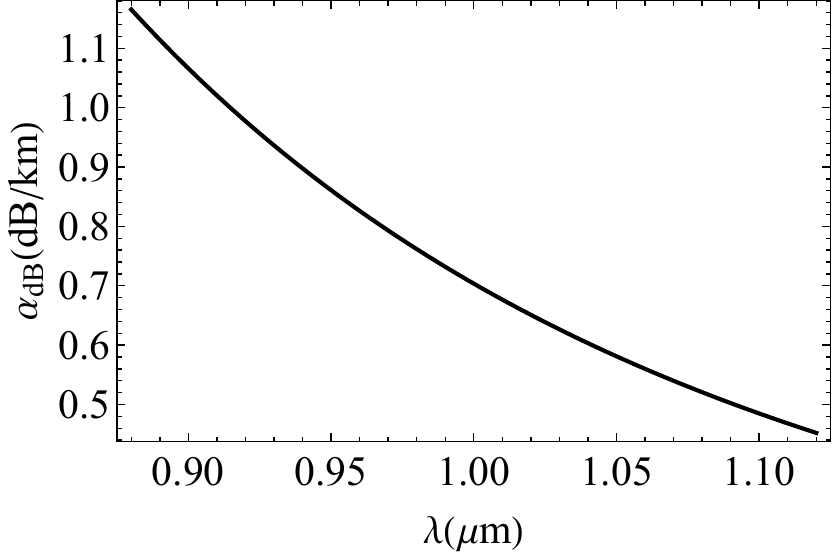}}
	\caption{Wavelength dependence of the attenuation coefficient, 
		expressed in dB/km, over the spectral range of interest in the 
		present work. The attenuation profile is the same as that 
		considered in Ref.~\cite{arevalo_deterministic_2026}.}
	\label{fApp01}
\end{figure}

For completeness, Fig.~\ref{fApp01} shows the 
wavelength dependence of the attenuation coefficient used 
in the present work. The attenuation expressed in dB/km, 
denoted by $\alpha_{\mathrm{dB}}(\lambda)$, is related to 
the frequency-dependent attenuation coefficient 
$\widehat{\alpha}(\omega)$ entering the propagation 
equation through
\begin{equation}
	\alpha_{\mathrm{dB}}(\lambda)=
	\frac{10}{\ln 10}\,
	\widehat{\alpha}\left(\frac{2\pi c}{\lambda}\right),
\end{equation}
where $\widehat{\alpha}(\omega)$ is expressed in 
$\mathrm{km}^{-1}$. The construction of this attenuation 
profile was discussed in detail in 
Ref.~\cite{arevalo_deterministic_2026} and is therefore not repeated 
here. Within the wavelength range of interest, the 
attenuation decreases monotonically with increasing 
wavelength, from approximately $1.17$~dB/km at 
$0.88\,\mu\mathrm{m}$ to $0.45$~dB/km at 
$1.12\,\mu\mathrm{m}$. Thus, as the spectrum shifts toward 
longer wavelengths during propagation, its energy is 
redistributed toward spectral regions characterized by 
lower attenuation. This wavelength dependence is relevant 
to the interpretation of the results obtained in the 
presence of dissipation.


\begin{thebibliography}{23}%
\makeatletter
\providecommand \@ifxundefined [1]{%
 \@ifx{#1\undefined}
}%
\providecommand \@ifnum [1]{%
 \ifnum #1\expandafter \@firstoftwo
 \else \expandafter \@secondoftwo
 \fi
}%
\providecommand \@ifx [1]{%
 \ifx #1\expandafter \@firstoftwo
 \else \expandafter \@secondoftwo
 \fi
}%
\providecommand \natexlab [1]{#1}%
\providecommand \enquote  [1]{``#1''}%
\providecommand \bibnamefont  [1]{#1}%
\providecommand \bibfnamefont [1]{#1}%
\providecommand \citenamefont [1]{#1}%
\providecommand \href@noop [0]{\@secondoftwo}%
\providecommand \href [0]{\begingroup \@sanitize@url \@href}%
\providecommand \@href[1]{\@@startlink{#1}\@@href}%
\providecommand \@@href[1]{\endgroup#1\@@endlink}%
\providecommand \@sanitize@url [0]{\catcode `\\12\catcode `\$12\catcode
  `\&12\catcode `\#12\catcode `\^12\catcode `\_12\catcode `\%12\relax}%
\providecommand \@@startlink[1]{}%
\providecommand \@@endlink[0]{}%
\providecommand \url  [0]{\begingroup\@sanitize@url \@url }%
\providecommand \@url [1]{\endgroup\@href {#1}{\urlprefix }}%
\providecommand \urlprefix  [0]{URL }%
\providecommand \Eprint [0]{\href }%
\providecommand \doibase [0]{https://doi.org/}%
\providecommand \selectlanguage [0]{\@gobble}%
\providecommand \bibinfo  [0]{\@secondoftwo}%
\providecommand \bibfield  [0]{\@secondoftwo}%
\providecommand \translation [1]{[#1]}%
\providecommand \BibitemOpen [0]{}%
\providecommand \bibitemStop [0]{}%
\providecommand \bibitemNoStop [0]{.\EOS\space}%
\providecommand \EOS [0]{\spacefactor3000\relax}%
\providecommand \BibitemShut  [1]{\csname bibitem#1\endcsname}%
\let\auto@bib@innerbib\@empty
\bibitem [{\citenamefont {Picozzi}\ \emph {et~al.}(2008)\citenamefont
  {Picozzi}, \citenamefont {Pitois},\ and\ \citenamefont
  {Millot}}]{picozzi_spectral_2008}%
  \BibitemOpen
  \bibfield  {author} {\bibinfo {author} {\bibfnamefont {A.}~\bibnamefont
  {Picozzi}}, \bibinfo {author} {\bibfnamefont {S.}~\bibnamefont {Pitois}},\
  and\ \bibinfo {author} {\bibfnamefont {G.}~\bibnamefont {Millot}},\
  }\bibfield  {title} {\bibinfo {title} {Spectral {Incoherent} {Solitons}: {A}
  {Localized} {Soliton} {Behavior} in the {Frequency} {Domain}},\ }\href
  {https://doi.org/10.1103/PhysRevLett.101.093901} {\bibfield  {journal}
  {\bibinfo  {journal} {Phys. Rev. Lett.}\ }\textbf {\bibinfo {volume} {101}},\
  \bibinfo {pages} {093901} (\bibinfo {year} {2008})}\BibitemShut {NoStop}%
\bibitem [{\citenamefont {Garnier}\ and\ \citenamefont
  {Picozzi}(2010)}]{garnier_unified_2010}%
  \BibitemOpen
  \bibfield  {author} {\bibinfo {author} {\bibfnamefont {J.}~\bibnamefont
  {Garnier}}\ and\ \bibinfo {author} {\bibfnamefont {A.}~\bibnamefont
  {Picozzi}},\ }\bibfield  {title} {\bibinfo {title} {Unified kinetic
  formulation of incoherent waves propagating in nonlinear media with
  noninstantaneous response},\ }\href
  {https://doi.org/10.1103/PhysRevA.81.033831} {\bibfield  {journal} {\bibinfo
  {journal} {Phys. Rev. A}\ }\textbf {\bibinfo {volume} {81}},\ \bibinfo
  {pages} {033831} (\bibinfo {year} {2010})}\BibitemShut {NoStop}%
\bibitem [{\citenamefont {Kibler}\ \emph {et~al.}(2011)\citenamefont {Kibler},
  \citenamefont {Michel}, \citenamefont {Kudlinski}, \citenamefont {Barviau},
  \citenamefont {Millot},\ and\ \citenamefont
  {Picozzi}}]{kibler_emergence_2011}%
  \BibitemOpen
  \bibfield  {author} {\bibinfo {author} {\bibfnamefont {B.}~\bibnamefont
  {Kibler}}, \bibinfo {author} {\bibfnamefont {C.}~\bibnamefont {Michel}},
  \bibinfo {author} {\bibfnamefont {A.}~\bibnamefont {Kudlinski}}, \bibinfo
  {author} {\bibfnamefont {B.}~\bibnamefont {Barviau}}, \bibinfo {author}
  {\bibfnamefont {G.}~\bibnamefont {Millot}},\ and\ \bibinfo {author}
  {\bibfnamefont {A.}~\bibnamefont {Picozzi}},\ }\bibfield  {title} {\bibinfo
  {title} {Emergence of spectral incoherent solitons through supercontinuum
  generation in a photonic crystal fiber},\ }\href
  {https://doi.org/10.1103/PhysRevE.84.066605} {\bibfield  {journal} {\bibinfo
  {journal} {Phys. Rev. E}\ }\textbf {\bibinfo {volume} {84}},\ \bibinfo
  {pages} {066605} (\bibinfo {year} {2011})}\BibitemShut {NoStop}%
\bibitem [{\citenamefont {Picozzi}\ \emph {et~al.}(2014)\citenamefont
  {Picozzi}, \citenamefont {Garnier}, \citenamefont {Hansson}, \citenamefont
  {Suret}, \citenamefont {Randoux}, \citenamefont {Millot},\ and\ \citenamefont
  {Christodoulides}}]{picozzi_optical_2014}%
  \BibitemOpen
  \bibfield  {author} {\bibinfo {author} {\bibfnamefont {A.}~\bibnamefont
  {Picozzi}}, \bibinfo {author} {\bibfnamefont {J.}~\bibnamefont {Garnier}},
  \bibinfo {author} {\bibfnamefont {T.}~\bibnamefont {Hansson}}, \bibinfo
  {author} {\bibfnamefont {P.}~\bibnamefont {Suret}}, \bibinfo {author}
  {\bibfnamefont {S.}~\bibnamefont {Randoux}}, \bibinfo {author} {\bibfnamefont
  {G.}~\bibnamefont {Millot}},\ and\ \bibinfo {author} {\bibfnamefont {D.~N.}\
  \bibnamefont {Christodoulides}},\ }\bibfield  {title} {\bibinfo {title}
  {Optical wave turbulence: {Towards} a unified nonequilibrium thermodynamic
  formulation of statistical nonlinear optics},\ }\href
  {https://doi.org/10.1016/j.physrep.2014.03.002} {\bibfield  {journal}
  {\bibinfo  {journal} {Phys. Rep.}\ }\textbf {\bibinfo {volume} {542}},\ \bibinfo
  {pages} {1} (\bibinfo {year} {2014})}\BibitemShut {NoStop}%
\bibitem [{\citenamefont {Garnier}\ \emph {et~al.}(2021)\citenamefont
  {Garnier}, \citenamefont {Baudin}, \citenamefont {Fusaro},\ and\
  \citenamefont {Picozzi}}]{garnier_incoherent_2021}%
  \BibitemOpen
  \bibfield  {author} {\bibinfo {author} {\bibfnamefont {J.}~\bibnamefont
  {Garnier}}, \bibinfo {author} {\bibfnamefont {K.}~\bibnamefont {Baudin}},
  \bibinfo {author} {\bibfnamefont {A.}~\bibnamefont {Fusaro}},\ and\ \bibinfo
  {author} {\bibfnamefont {A.}~\bibnamefont {Picozzi}},\ }\bibfield  {title}
  {\bibinfo {title} {Incoherent localized structures and hidden coherent
  solitons from the gravitational instability of the
  {Schr{\"o}dinger}-{Poisson} equation},\ }\href
  {https://doi.org/10.1103/PhysRevE.104.054205} {\bibfield  {journal} {\bibinfo
   {journal} {Phys. Rev. E}\ }\textbf {\bibinfo {volume} {104}},\ \bibinfo
  {pages} {054205} (\bibinfo {year} {2021})}\BibitemShut {NoStop}%
\bibitem [{\citenamefont {Xu}\ \emph {et~al.}(2014)\citenamefont {Xu},
  \citenamefont {Garnier}, \citenamefont {Conforti},\ and\ \citenamefont
  {Picozzi}}]{xu_generalized_2014}%
  \BibitemOpen
  \bibfield  {author} {\bibinfo {author} {\bibfnamefont {G.}~\bibnamefont
  {Xu}}, \bibinfo {author} {\bibfnamefont {J.}~\bibnamefont {Garnier}},
  \bibinfo {author} {\bibfnamefont {M.}~\bibnamefont {Conforti}},\ and\
  \bibinfo {author} {\bibfnamefont {A.}~\bibnamefont {Picozzi}},\ }\bibfield
  {title} {\bibinfo {title} {Generalized description of spectral incoherent
  solitons},\ }\href
  {https://doi.org/10.1364/OL.39.004192} {\bibfield  {journal} {\bibinfo
  {journal} {Opt. Lett.}\ }\textbf {\bibinfo {volume} {39}},\ \bibinfo
  {pages} {4192} (\bibinfo {year} {2014})}\BibitemShut {NoStop}%
\bibitem [{\citenamefont {Horowitz}\ \emph {et~al.}(1997)\citenamefont
  {Horowitz}, \citenamefont {Barad},\ and\ \citenamefont
  {Silberberg}}]{horowitz_noiselike_1997}%
  \BibitemOpen
  \bibfield  {author} {\bibinfo {author} {\bibfnamefont {M.}~\bibnamefont
  {Horowitz}}, \bibinfo {author} {\bibfnamefont {Y.}~\bibnamefont {Barad}},\
  and\ \bibinfo {author} {\bibfnamefont {Y.}~\bibnamefont {Silberberg}},\
  }\bibfield  {title} {\bibinfo {title} {Noiselike pulses with a broadband
  spectrum generated from an erbium-doped fiber laser},\ }\href
  {https://doi.org/10.1364/OL.22.000799} {\bibfield  {journal} {\bibinfo
  {journal} {Opt. Lett.}\ }\textbf {\bibinfo {volume} {22}},\ \bibinfo
  {pages} {799} (\bibinfo {year} {1997})}\BibitemShut {NoStop}%
\bibitem [{\citenamefont {Kobtsev}\ \emph {et~al.}(2009)\citenamefont
  {Kobtsev}, \citenamefont {Kukarin}, \citenamefont {Smirnov}, \citenamefont
  {Turitsyn},\ and\ \citenamefont {Latkin}}]{kobtsev_generation_2009}%
  \BibitemOpen
  \bibfield  {author} {\bibinfo {author} {\bibfnamefont {S.}~\bibnamefont
  {Kobtsev}}, \bibinfo {author} {\bibfnamefont {S.}~\bibnamefont {Kukarin}},
  \bibinfo {author} {\bibfnamefont {S.}~\bibnamefont {Smirnov}}, \bibinfo
  {author} {\bibfnamefont {S.}~\bibnamefont {Turitsyn}},\ and\ \bibinfo
  {author} {\bibfnamefont {A.}~\bibnamefont {Latkin}},\ }\bibfield  {title}
  {\bibinfo {title} {Generation of double-scale femto/pico-second optical lumps
  in mode-locked fiber lasers},\ }\href {https://doi.org/10.1364/OE.17.020707}
  {\bibfield  {journal} {\bibinfo  {journal} {Opt. Express}\ }\textbf
  {\bibinfo {volume} {17}},\ \bibinfo {pages} {20707} (\bibinfo {year}
  {2009})}\BibitemShut {NoStop}%
\bibitem [{\citenamefont {Turnali}\ \emph {et~al.}(2022)\citenamefont
  {Turnali}, \citenamefont {Xu},\ and\ \citenamefont
  {Sander}}]{turnali_noise-like_2022}%
  \BibitemOpen
  \bibfield  {author} {\bibinfo {author} {\bibfnamefont {A.}~\bibnamefont
  {Turnali}}, \bibinfo {author} {\bibfnamefont {S.}~\bibnamefont {Xu}},\ and\
  \bibinfo {author} {\bibfnamefont {M.~Y.}\ \bibnamefont {Sander}},\ }\bibfield
   {title} {\bibinfo {title} {Noise-like pulse generation and amplification
  from soliton pulses},\ }\href {https://doi.org/10.1364/OE.453946} {\bibfield
  {journal} {\bibinfo  {journal} {Opt. Express}\ }\textbf {\bibinfo
  {volume} {30}},\ \bibinfo {pages} {13977} (\bibinfo {year}
  {2022})}\BibitemShut {NoStop}%
\bibitem [{\citenamefont {Kobtsev}(2023)}]{kobtsev_noise-like_2023}%
  \BibitemOpen
  \bibfield  {author} {\bibinfo {author} {\bibfnamefont {S.}~\bibnamefont
  {Kobtsev}},\ }\bibfield  {title} {\bibinfo {title} {Noise-like {Pulses} as a
  {Source} of {Pump} {Energy}},\ }\href
  {https://doi.org/10.3390/photonics10030233} {\bibfield  {journal} {\bibinfo
  {journal} {Photonics}\ }\textbf {\bibinfo {volume} {10}},\ \bibinfo {pages}
  {233} (\bibinfo {year} {2023})}\BibitemShut {NoStop}%
\bibitem [{\citenamefont {Zhou}\ \emph {et~al.}(2022)\citenamefont {Zhou},
  \citenamefont {Chu}, \citenamefont {Qian}, \citenamefont {Liang},
  \citenamefont {Komarov}, \citenamefont {Tang}, \citenamefont {Tang},
  \citenamefont {Zhu},\ and\ \citenamefont {Zhao}}]{zhou_investigation_2022}%
  \BibitemOpen
  \bibfield  {author} {\bibinfo {author} {\bibfnamefont {Y.}~\bibnamefont
  {Zhou}}, \bibinfo {author} {\bibfnamefont {X.}~\bibnamefont {Chu}}, \bibinfo
  {author} {\bibfnamefont {Y.}~\bibnamefont {Qian}}, \bibinfo {author}
  {\bibfnamefont {C.}~\bibnamefont {Liang}}, \bibinfo {author} {\bibfnamefont
  {A.}~\bibnamefont {Komarov}}, \bibinfo {author} {\bibfnamefont
  {X.}~\bibnamefont {Tang}}, \bibinfo {author} {\bibfnamefont {M.}~\bibnamefont
  {Tang}}, \bibinfo {author} {\bibfnamefont {H.}~\bibnamefont {Zhu}},\ and\
  \bibinfo {author} {\bibfnamefont {L.}~\bibnamefont {Zhao}},\ }\bibfield
  {title} {\bibinfo {title} {Investigation of noise-like pulse evolution in
  normal dispersion fiber lasers mode-locked by nonlinear polarization
  rotation},\ }\href {https://doi.org/10.1364/OE.469895} {\bibfield  {journal}
  {\bibinfo  {journal} {Opt. Express}\ }\textbf {\bibinfo {volume} {30}},\
  \bibinfo {pages} {35041} (\bibinfo {year} {2022})}\BibitemShut {NoStop}%
\bibitem [{\citenamefont {Wang}\ \emph {et~al.}(2022)\citenamefont {Wang},
  \citenamefont {Wang}, \citenamefont {Song}, \citenamefont {Fan},\ and\
  \citenamefont {Liu}}]{wang_real-time_2022}%
  \BibitemOpen
  \bibfield  {author} {\bibinfo {author} {\bibfnamefont {X.}~\bibnamefont
  {Wang}}, \bibinfo {author} {\bibfnamefont {Z.}~\bibnamefont {Wang}}, \bibinfo
  {author} {\bibfnamefont {Y.}~\bibnamefont {Song}}, \bibinfo {author}
  {\bibfnamefont {D.}~\bibnamefont {Fan}},\ and\ \bibinfo {author}
  {\bibfnamefont {J.}~\bibnamefont {Liu}},\ }\bibfield  {title} {\bibinfo
  {title} {Real-time dynamics of noise-like vector pulses in a figure-eight
  fiber laser},\ }\href {https://doi.org/10.1364/OE.454413} {\bibfield
  {journal} {\bibinfo  {journal} {Opt. Express}\ }\textbf {\bibinfo
  {volume} {30}},\ \bibinfo {pages} {9137} (\bibinfo {year}
  {2022})}\BibitemShut {NoStop}%
\bibitem [{\citenamefont {Xu}\ \emph {et~al.}(2018)\citenamefont {Xu},
  \citenamefont {Tian},\ and\ \citenamefont {Song}}]{xu_noise-like_2018}%
  \BibitemOpen
  \bibfield  {author} {\bibinfo {author} {\bibfnamefont {R.-Q.}\ \bibnamefont
  {Xu}}, \bibinfo {author} {\bibfnamefont {J.-R.}\ \bibnamefont {Tian}},\ and\
  \bibinfo {author} {\bibfnamefont {Y.-R.}\ \bibnamefont {Song}},\ }\bibfield
  {title} {\bibinfo {title} {Noise-like pulses with a 14.5 fs spike generated
  in an {Yb}-doped fiber nonlinear amplifier},\ }\href
  {https://doi.org/10.1364/OL.43.001910} {\bibfield  {journal} {\bibinfo
  {journal} {Opt. Lett.}\ }\textbf {\bibinfo {volume} {43}},\ \bibinfo
  {pages} {1910} (\bibinfo {year} {2018})}\BibitemShut {NoStop}%
\bibitem [{\citenamefont {Runge}\ \emph {et~al.}(2013)\citenamefont {Runge},
  \citenamefont {Aguergaray}, \citenamefont {Broderick},\ and\ \citenamefont
  {Erkintalo}}]{runge_coherence_2013}%
  \BibitemOpen
  \bibfield  {author} {\bibinfo {author} {\bibfnamefont {A.~F.~J.}\
  \bibnamefont {Runge}}, \bibinfo {author} {\bibfnamefont {C.}~\bibnamefont
  {Aguergaray}}, \bibinfo {author} {\bibfnamefont {N.~G.~R.}\ \bibnamefont
  {Broderick}},\ and\ \bibinfo {author} {\bibfnamefont {M.}~\bibnamefont
  {Erkintalo}},\ }\bibfield  {title} {\bibinfo {title} {Coherence and
  shot-to-shot spectral fluctuations in noise-like ultrafast fiber lasers},\
  }\href {https://doi.org/10.1364/OL.38.004327} {\bibfield  {journal} {\bibinfo
   {journal} {Opt. Lett.}\ }\textbf {\bibinfo {volume} {38}},\ \bibinfo
  {pages} {4327} (\bibinfo {year} {2013})}\BibitemShut {NoStop}%
\bibitem [{\citenamefont {Genty}\ \emph {et~al.}(2016)\citenamefont {Genty},
  \citenamefont {Friberg},\ and\ \citenamefont {Turunen}}]{genty_chapter_2016}%
  \BibitemOpen
  \bibfield  {author} {\bibinfo {author} {\bibfnamefont {G.}~\bibnamefont
  {Genty}}, \bibinfo {author} {\bibfnamefont {A.~T.}\ \bibnamefont {Friberg}},\
  and\ \bibinfo {author} {\bibfnamefont {J.}~\bibnamefont {Turunen}},\
  }\bibfield  {title} {\bibinfo {title} {Chapter {Two} - {Coherence} of
  {Supercontinuum} {Light}},\ }in\ \href
  {https://doi.org/10.1016/bs.po.2015.10.002} {\emph {\bibinfo {booktitle}
  {Progress in {Optics}}}},\ Vol.~\bibinfo {volume} {61},\ \bibinfo {editor}
  {edited by\ \bibinfo {editor} {\bibfnamefont {T.~D.}\ \bibnamefont
  {Visser}}}\ (\bibinfo  {publisher} {Elsevier},\ \bibinfo {year} {2016})\ pp.\
  \bibinfo {pages} {71--112}\BibitemShut {NoStop}%
\bibitem [{\citenamefont {Arévalo}(2026)}]{arevalo_deterministic_2026}%
  \BibitemOpen
  \bibfield  {author} {\bibinfo {author} {\bibfnamefont {E.}~\bibnamefont
  {Arévalo}},\ }\bibfield  {title} {\bibinfo {title} {Deterministic emergence
  and {Raman}-induced redshifting of phase-disordered spectral states},\ }\href
  {https://doi.org/10.1103/24h5-6b9l} {\bibfield  {journal} {\bibinfo
  {journal} {Phys. Rev. E}\ }\textbf {\bibinfo {volume} {114}},\ \bibinfo
  {pages} {064215} (\bibinfo {year} {2026})}\BibitemShut {NoStop}%
\bibitem [{\citenamefont {Mandel}\ and\ \citenamefont
  {Wolf}(1995)}]{mandel_optical_1995}%
  \BibitemOpen
  \bibfield  {author} {\bibinfo {author} {\bibfnamefont {L.}~\bibnamefont
  {Mandel}}\ and\ \bibinfo {author} {\bibfnamefont {E.}~\bibnamefont
  {Wolf}},\ }\href@noop {} {\emph {\bibinfo {title} {Optical Coherence and
  Quantum Optics}}}\ (\bibinfo
  {publisher} {Cambridge University Press},\ \bibinfo {address} {Cambridge},\
  \bibinfo {year} {1995})\BibitemShut {NoStop}%
\bibitem [{\citenamefont {Wolf}(2007)}]{wolf_introduction_2007}%
  \BibitemOpen
  \bibfield  {author} {\bibinfo {author} {\bibfnamefont {E.}~\bibnamefont
  {Wolf}},\ }\href@noop {} {\emph {\bibinfo {title} {Introduction to the Theory
  of Coherence and Polarization of Light}}}\ (\bibinfo  {publisher} {Cambridge University Press},\ \bibinfo {address} {Cambridge},\ \bibinfo {year} {2007})\BibitemShut
  {NoStop}%
\bibitem [{\citenamefont {Wolf}(1982)}]{wolf_new_1982}%
  \BibitemOpen
  \bibfield  {author} {\bibinfo {author} {\bibfnamefont {E.}~\bibnamefont
  {Wolf}},\ }\bibfield  {title} {\bibinfo {title} {New theory of partial
  coherence in the space–frequency domain. {Part} {I}: spectra and cross
  spectra of steady-state sources},\ }\href
  {https://doi.org/10.1364/JOSA.72.000343} {\bibfield  {journal} {\bibinfo
  {journal} {J. Opt. Soc. Am.}\ }\textbf {\bibinfo {volume} {72}},\
  \bibinfo {pages} {343} (\bibinfo {year} {1982})}\BibitemShut {NoStop}%
\bibitem [{\citenamefont {Starikov}\ and\ \citenamefont
  {Wolf}(1982)}]{starikov_coherent-mode_1982}%
  \BibitemOpen
  \bibfield  {author} {\bibinfo {author} {\bibfnamefont {A.}~\bibnamefont
  {Starikov}}\ and\ \bibinfo {author} {\bibfnamefont {E.}~\bibnamefont
  {Wolf}},\ }\bibfield  {title} {\bibinfo {title} {Coherent-mode representation
  of {Gaussian} {Schell}-model sources and of their radiation fields},\ }\href
  {https://doi.org/10.1364/JOSA.72.000923} {\bibfield  {journal} {\bibinfo
  {journal} {J. Opt. Soc. Am.}\ }\textbf {\bibinfo {volume} {72}},\
  \bibinfo {pages} {923} (\bibinfo {year} {1982})}\BibitemShut {NoStop}%
\bibitem [{\citenamefont {Yamazoe}\ and\ \citenamefont
  {Neureuther}(2011)}]{yamazoe_numerical_2011}%
  \BibitemOpen
  \bibfield  {author} {\bibinfo {author} {\bibfnamefont {K.}~\bibnamefont
  {Yamazoe}}\ and\ \bibinfo {author} {\bibfnamefont {A.~R.}\ \bibnamefont
  {Neureuther}},\ }\bibfield  {title} {\bibinfo {title} {Numerical experiment
  of the {Shannon} entropy in partially coherent imaging by {Koehler}
  illumination to show the relationship to degree of coherence},\ }\href
  {https://doi.org/10.1364/JOSAA.28.000448} {\bibfield  {journal} {\bibinfo
  {journal} {J. Opt. Soc. Am. A}\ }\textbf {\bibinfo {volume} {28}},\
  \bibinfo {pages} {448} (\bibinfo {year} {2011})}\BibitemShut {NoStop}%
\bibitem [{\citenamefont {Agrawal}(2019)}]{agrawal_nonlinear_2019}%
  \BibitemOpen
  \bibfield  {author} {\bibinfo {author} {\bibfnamefont {G.~P.}~\bibnamefont
  {Agrawal}},\ }\href@noop {} {\emph {\bibinfo {title} {Nonlinear Fiber Optics}}},\
  \bibinfo {edition} {6th}\ ed.\
  (\bibinfo  {publisher} {Academic Press},\ \bibinfo {address} {London,
  England},\ \bibinfo {year} {2019})\BibitemShut {NoStop}%
\bibitem [{\citenamefont {Boyd}(2008)}]{boyd_nonlinear_2008}%
  \BibitemOpen
  \bibfield  {author} {\bibinfo {author} {\bibfnamefont {R.~W.}\ \bibnamefont
  {Boyd}},\ }\href@noop {} {\emph {\bibinfo {title} {Nonlinear Optics}}},\ \bibinfo {edition} {3rd}\ ed.\ (\bibinfo
  {publisher} {Academic Press},\ \bibinfo {address} {Burlington, MA},\ \bibinfo
  {year} {2008})\BibitemShut {NoStop}%
\end{thebibliography}
\end{document}